\documentclass[aos]{imsart}

\RequirePackage{amsthm,amsmath,amsfonts,amssymb}
\RequirePackage[numbers,sort&compress]{natbib}
\RequirePackage[colorlinks,citecolor=blue,urlcolor=blue]{hyperref}
\RequirePackage{graphicx}
\usepackage{booktabs}
\usepackage{xcolor}

\startlocaldefs
\theoremstyle{plain}

\newtheorem{theorem}{Theorem}[section]
\newtheorem{lemma}[theorem]{Lemma}

\newtheorem{assumption}{Assumption}
\newtheorem{remark}{Remark}
\theoremstyle{definition}

\usepackage{amsmath}
\DeclareMathOperator*{\argmax}{arg\,max}

\endlocaldefs
\begin{document}

\begin{frontmatter}
\title{Spatial Disaggregation of Temporally Dependent Data: Identification, Inference, and Anchoring}
\runtitle{Spatial Disaggregation of Time Series}

\begin{aug}
\author[A]{\fnms{N.A.}~\snm{Cruz} \thanks{[\textbf{Corresponding author}]}\ead[label=e1]{nelson-alirio.cruz@uib.es}\orcid{0000-0002-7370-5111}} 
\and
\author[A]{\fnms{A.}~\snm{Tobar-Nicolau}\ead[label=e2]{adrian.tobar@uib.es}\orcid{0000-0003-0198-2475}}
\and
\author[A]{\fnms{R.}~\snm{Alberich}\ead[label=e3]{r.alberich@uib.es}\orcid{0000-0002-0707-8607}}
\and
\author[A]{\fnms{A.}~\snm{Mir}\ead[label=e4]{arnau.mir@uib.es}\orcid{0000-0001-5282-3699}}
\address[A]{Data Modelling and Statistical Learning (MoDAE), Department of Mathematics and Computer Science, University of the Balearic Islands, Palma 07122, Spain. Artificial Intelligence Research Institute of the Balearic Islands (IAIB), Department of Mathematics and Computer Science, University of the Balearic Islands, Palma 07122, Spain.\printead[presep={ ,\ }]{e1,e2,e3,e4}}
\end{aug}

\begin{abstract}
This paper develops the statistical theory for spatial disaggregation of time series when regional observations are unavailable and only aggregate totals are observed. We model latent regional trajectories through a spatial autoregressive and temporal AR(1) process, subject to linear aggregation constraints. We derive explicit Fisher information matrices, establish identifiability, consistency and asymptotic normality, and obtain closed-form asymptotic covariance expressions. We extend inference to non-Gaussian innovations using quasi-maximum likelihood and robust sandwich covariance estimators. We further characterize anchoring, showing how limited observations of regional series mitigate confounding between spatial dependence and innovation variance, increase information and improve estimation efficiency and reconstruction.
\end{abstract}



\end{frontmatter}

\section{Introduction}

The statistical analysis of spatiotemporal data has received considerable attention due to the simultaneous presence of spatial dependence across units and temporal autocorrelation within series. Spatial autoregressive (SAR) models provide a principled framework for representing cross-sectional interactions, while temporal autoregressive specifications account for serial dependence. The integration of these components has led to increasingly sophisticated spatiotemporal models capable of describing complex dependence structures and spillover mechanisms \citep{lesage2015introduction, gelfand2019handbook}. 

Most existing work, however, assumes that the spatial process is directly observed, allowing estimation and inference to be performed using the complete disaggregated information. A fundamental challenge arises when the spatial units of interest are only partially observed and available measurements correspond to aggregates of the underlying process. In such settings, the latent disaggregated series must be recovered from aggregate observations linked through linear constraints, giving rise to a spatiotemporal inverse problem. Classical temporal disaggregation and benchmarking methods, including the influential Chow--Lin approach and related extensions \citep{chow1971best}, provide estimators of latent series by exploiting auxiliary information and temporal dependence. However, these methods are primarily designed for purely temporal settings and generally neglect spatial dependence. As a consequence, they may fail to adequately characterize uncertainty and may provide suboptimal reconstructions when the latent units interact through spatial spillovers.

A large literature has studied temporal and contemporaneous disaggregation using auxiliary indicators and aggregation constraints. Classical benchmarking and temporal disaggregation methods, such as Chow--Lin and its extensions, exploit auxiliary covariates and temporal dependence to recover latent series from aggregate observations \citep{chow1971best, guerrero1999temporal, proietti2011multivariate}. Structural and multivariate extensions further improve reconstruction accuracy by incorporating richer temporal dynamics and cross-series information \citep{moauro2005temporal, proietti2011multivariate}. However, these approaches are primarily designed for temporal disaggregation and generally assume cross-sectional independence among the latent units. Existing attempts to incorporate spatial information into disaggregation and regional forecasting include autoregressive and machine-learning based approaches \citep{cuevas2015, han2024sarn}.
\newline
While these methods often improve predictive performance, they typically lack a complete econometric framework linking the latent disaggregated process, the spatial dependence structure, and the aggregation mechanism. In many cases, the aggregation operator is omitted, dependence dynamics are imposed in an ad hoc manner, or the resulting models sacrifice interpretability in favor of prediction. More generally, aggregation itself is known to alter the statistical properties of the underlying process, modifying temporal and spatial dependence structures and complicating statistical inference \citep{marcellino1999some, otto2025spatial}. These distortions become particularly relevant when the data-generating mechanism operates at the disaggregated level while only aggregate observations are available. In such settings, reliable reconstruction requires a framework that simultaneously respects aggregation identities, explicitly models spatial spillovers, and accommodates the irregular availability of disaggregated observations across time and space.
\newline
The present problem is therefore fundamentally different from classical temporal disaggregation. When only aggregate totals are observed, spatial dependence governs the information available for reconstruction, and ignoring the spatial structure may lead to poor recovery of latent series and misleading measures of uncertainty. At the same time, strong spatial dependence can generate near-identification issues between structural dependence parameters and innovation variance, making inference particularly challenging. These difficulties motivate the development of a methodology that explicitly exploits the underlying spatiotemporal dependence structure while preserving coherent uncertainty quantification.
\newline
A preliminary version of the spatial disaggregation framework was introduced in \cite{tobar2025spatial}, where latent regional series were modeled through a SAR--AR(1) specification under aggregation constraints. That work established local identifiability, likelihood-based estimation, and best linear unbiased prediction of the latent process, and demonstrated the empirical feasibility of the approach through simulation studies and an application to Spanish regional GDP.

This article develops a rigorous theoretical framework for the spatiotemporal disaggregation of time series under SAR--AR(1) dependence. Building on the disaggregation framework introduced in \cite{tobar2025spatial}, the present article contributes to the inferential theory of aggregated spatiotemporal systems in four directions. First, we derive explicit Fisher information matrices and establish global identifiability of all model parameters. Second, we obtain asymptotic normality results together with closed-form covariance expressions. Third, we extend the theory to non-Gaussian innovations through a quasi-maximum likelihood framework and derive robust sandwich covariance estimators. Fourth, we quantify analytically the role of anchoring constraints and show how partial observations increase information and improve estimation efficiency. 
\newline
More broadly, our framework provides a unified treatment of spatial dependence, temporal correlation, and linear aggregation constraints. The resulting theory extends classical disaggregation methods to settings where latent spatial units interact through spillover effects and only aggregate observations are available, thereby providing a rigorous basis for reconstruction, uncertainty quantification, and statistical inference in spatiotemporal disaggregation problems.
\newline 
The main contributions of this paper are fourfold. First, we formulate spatial disaggregation under aggregation constraints as a spatiotemporal inverse problem driven by a SAR--AR(1) latent process. Second, we establish identifiability, consistency, and asymptotic normality of the resulting estimators. Third, we derive robust sandwich covariance estimators that remain valid under non-Gaussian innovations with finite higher-order moments. Fourth, we formally characterize the role of anchoring and show how a limited number of observed disaggregated periods substantially increases Fisher information and improves estimation efficiency. Together, these results provide both a theoretical and practical framework for spatial disaggregation with statistically valid inference.
\newline
The remainder of the paper is organized as follows. Section~2 introduces the model and notation. Section~3 develops the estimation methodology and asymptotic theory. Section~4 presents Monte Carlo evidence on finite-sample performance, and Section~5 concludes.

\section{Model Setup and Notation}

Let $\mathbf{y}=(y_{1}, \ldots, y_{t}, \ldots, y_T)^\top$ denote a time series measured for the entire spatial domain $\mathcal{R}$, 
which is subdivided into $n$ disjoint spatial units $\{\mathcal{R}_1, \ldots, \mathcal{R}_n\}$. 
Let $\mathbf{x}_{it}=(x_{it1}, \ldots, x_{itk})^\top$ be a $k$-dimensional vector of explanatory variables measured in region $i$ at time $t$, and let $\mathbf{c} = (c_1, \ldots, c_n)^\top$ denote a vector of spatial aggregation weights. 
The unobserved disaggregated values $y_{it}$ satisfy the consistency restriction:
\begin{equation}
    \sum_{i=1}^n c_i y_{it} = y_t, \qquad \text{ for all } t \in\{ 1, \ldots, T\}.
\end{equation}
The objective is to estimate the unobserved series $\mathbf{y}_{i\bullet}=(y_{i1}, \ldots, y_{iT})^\top$ for each spatial unit $\mathcal{R}_i$ using the available aggregated information $\mathbf{y}$ and each matrix of covariates $\mathbf{X}_{i\bullet}=(\mathbf{x}_{i1}, \ldots, \mathbf{x}_{iT})^\top$.
Since it is assumed that spatial regions are correlated with each other, a spatial weights matrix $\mathbf{W}=(w_{ij})_{n\times n}$ is assumed to be known and constant over time $t=1, \ldots,T$. 
A spatial autoregressive (SAR) model with time-constant common parameters $\rho$ and $\pmb{\beta}$ over each time $t$ and an autoregressive model (AR(1)) with common parameter $\phi$ in each spatial unit $i$ are mixed to form the proposed model originally proposed in \cite{tobar2025spatial} as follows
\begin{equation}
    y_{it} = \rho \sum_{j=1}^n w_{ij} y_{jt} + \mathbf{x}_{it}^\top \pmb{\beta} + u_{it},\qquad u_{it}=\phi u_{i(t-1)}+\epsilon_{it}
    \label{eq:sar_basic}
\end{equation}
where $u_{it}$ denotes the SAR unobservable residual, and $\epsilon_{it}$ is a noise associate to the AR(1) process. To begin building model properties, we must make assumptions about the noise of the AR(1) model. The model is built on the following assumptions
\begin{assumption}\label{asum:1}
    The noises $\epsilon_{it}$, $i=1, \ldots,n$ and $t=1,\ldots,T$ are i.i.d with mean zero and variance $\sigma^2$. The value $\mathbb{E}(\vert \epsilon_{it} \vert^{4+\gamma})$ for some $\gamma>0$ exists for all $i=1, \ldots,n$ and $t=1, \ldots,T$.
\end{assumption}
Assumption~\ref{asum:1} constitutes the most fundamental requirement, ensuring the existence of the first four moments of both the errors $\epsilon_{it}$ and the disaggregated variables $y_{it}$. 
Under this assumption, the covariance matrix of each unobservable series of residuals $\mathbf{u}_{i\bullet}=(u_{i1}, \ldots, u_{iT})^\top$ is:
\begin{equation}
    \pmb{\Sigma}_{\mathbf{u}} = \mbox{Var}(\mathbf{u}_{i\bullet})
    = \frac{\sigma^2}{1 - \phi^2}
    \begin{pmatrix}
    1 & \phi & \phi^2 & \cdots & \phi^{T-1} \\
    \phi & 1 & \phi & \cdots & \phi^{T-2} \\
    \phi^2 & \phi & 1 & \cdots & \phi^{T-3} \\
    \vdots & \vdots & \vdots & \ddots & \vdots \\
    \phi^{T-1} & \phi^{T-2} & \phi^{T-3} & \cdots & 1
    \end{pmatrix}.
    \label{eq:sigmaU}
\end{equation}
Under Assumption~\ref{asum:1}, it follows that $\mbox{Var}(\mathbf{u}_{i\bullet})=\mbox{Var}(\mathbf{u}_{j\bullet})$ for all $i=1, \ldots, n$. Let $\mathbf{y}_{\bullet t}=(y_{1t}, \ldots, y_{nt})^\top$ be the spatial unknown disaggregation at time $t$, $\mathbf{Y}=(y_{it})_{n\times T}=(\mathbf{y}_{\bullet 1}:\cdots:\mathbf{y}_{\bullet T})$ the matrix of all disaggregated unknown time series, and $\mathbf{v}=\mbox{vec}(\mathbf{Y})$ the vec operator, such that $\mathbf{v}=(y_{11}, y_{21},\ldots, y_{n1},y_{12}, \ldots, y_{n2}, \ldots, y_{nT} )^\top$. Let $\mathbf{U}=(\mathbf{u}_{\bullet 1}:\cdots:\mathbf{u}_{\bullet T})$, and $\mathbf{u}=(u_{11}, u_{21},\ldots, u_{n1},u_{12}, \ldots, u_{n2}, \ldots, u_{nT} )^\top$ be the vector of stacked unobservable errors.  Let $\mathbf{X}=(\mathbf{X}_{\bullet 1}^\top:\cdots:\mathbf{X}_{\bullet T}^\top)^\top$ be the matrix of all covariates associated to the vector $\mathbf{v}$, then, model~\eqref{eq:sar_basic} can be written compactly as:
\begin{equation}
    \mathbf{v} = \rho (\mathbb{I}_T \otimes \mathbf{W}) \mathbf{v} + \mathbf{X}\pmb{\beta} + \mathbf{u},
    \label{eq:sar_matrix}
\end{equation}
where $\otimes$ denotes the Kronecker product and $\mathbb{I}_T$ is the $T \times T$ identity matrix. From Equation~\ref{eq:sar_matrix} it follows that
\begin{align}
     \mathbf{v} - \rho (\mathbb{I}_T \otimes \mathbf{W}) \mathbf{v} &= \mathbf{X}\pmb{\beta} + \mathbf{u},\nonumber\\
     (\mathbb{I}_{nT} - \rho (\mathbb{I}_T \otimes \mathbf{W})) \mathbf{v}& = \mathbf{X}\pmb{\beta} + \mathbf{u},\nonumber\\
     \left(\mathbb{I}_T \otimes (\mathbb{I}_n - \rho \mathbf{W})\right)\mathbf{v}& = \mathbf{X}\pmb{\beta} + \mathbf{u}.\label{ec:cerovv}
\end{align}
\begin{assumption}\label{asum:2}
    The elements $w_{ij}$ satisfy that $\sum_{j=1}^n w_{ij}=1$, $i=1, \ldots,n$ and there exists $ j \neq j'$ such that:
    \begin{equation*}
        \sum_{i=1}^n w_{ij} \neq \sum_{i=1}^n  w_{ij'} .
    \end{equation*}
\end{assumption}
The matrix $\mathbf{W}$ is assumed to be known; therefore, it can be row-standardized directly.
The second part of Assumption~\ref{asum:2} ensures that at least one spatial unit receives contributions from a set of neighbors that is not identical to the set of neighbors to which it contributes. This assumption avoids the degeneracy of a completely symmetric case.

\begin{assumption}\label{asum:3}
   The value $n>2$ is fixed for all $t=1, \ldots, T$ and $\vert \rho \vert<1$, $\vert \phi \vert<1$
\end{assumption}
Having $n > 2$ ensures 
a minimal spatial structure. Other assumptions guarantee the following properties.
\begin{lemma}\label{lemma:invertibility_A}
Let $\mathbf{A}=\mathbb{I}_n - \rho \mathbf{W}$ and $\pmb{\Sigma}_{\mathbf{v}}=\mbox{Var}(\mathbf{v})$. Under Assumptions~\ref{asum:2} and~\ref{asum:3}, $\mathbf{A}$ and $\pmb{\Sigma}_{\mathbf{v}}$ are invertible, positive definite, and its inverse admits the following Kronecker-structured representation:
\begin{align}
\mathbf{v}&=\left(\mathbb{I}_T \otimes \mathbf{A}^{-1}\right)\mathbf{X}\pmb{\beta} + \left(\mathbb{I}_T \otimes \mathbf{A}^{-1}\right)\mathbf{u}\label{ec:primerAv}\\
\mathbf{A}^{-1} &= \sum_{j=0}^{\infty} \rho^j \mathbf{W}^j\label{ec:invAA}\\
\pmb{\Sigma}_{\mathbf{v}}&=\pmb{\Sigma}_{\mathbf{u}}\otimes\left(\mathbf{A}^\top\mathbf{A}\right)^{-1}\label{ec:sigmavv}
\end{align}
\end{lemma}

\begin{proof}
See Supplementary File 1
\end{proof}
From Lemma~\ref{lemma:invertibility_A}, the spatiotemporal dependence structure induces correlation over time within each region. 

Now we define the aggregation matrix $\mathbf{C}$ 
\begin{equation}
    \mathbf{C} =\begin{pmatrix}
\underbrace{c_1 \; c_2 \; \cdots \; c_n}_{n} &\mathbf{0} &\mathbf{0} & \cdots &\mathbf{0} \\
\mathbf{0} & \underbrace{c_1 \; c_2 \; \cdots \; c_n}_{n} &\mathbf{0} & \cdots &\mathbf{0} \\
\vdots & \vdots & \ddots & \vdots & \vdots \\
\mathbf{0} &\mathbf{0} & \cdots &\mathbf{0} & \underbrace{c_1 \; c_2 \; \cdots \; c_n}_{n}
\end{pmatrix}= \mathbb{I}_T \otimes \mathbf{c}^\top, 
\end{equation}
so that $\mathbf{C}\mathbf{v} = \mathbf{y}$. Applying the aggregation matrix $\mathbf{C}$ over $\mathbf{y}$ yields:
\begin{align}
    \mathbf{y}
    &= \mathbf{C}\mathbf{v}= \mathbf{C}\left(\mathbb{I}_T \otimes \mathbf{A}^{-1}\right)\mathbf{X}\pmb{\beta}
     + \mathbf{C}\left(\mathbb{I}_T \otimes \mathbf{A}^{-1}\right)\mathbf{u}.
    \label{eq:sar_aggregated}
\end{align}
\begin{assumption}\label{asum:4}
  The vector $\mathbf{c}$ is fixed, nonzero, and known for all $t\in\{1, \ldots, T\}$.
\end{assumption}
Assumption~\ref{asum:4} guarantees that the mechanism of aggregation is known at all times and remains constant over time. 
A simple case corresponds to equal weights $c_i = 1$, in which the aggregate series is simply the sum of the unobserved individual series across all spatial units.
Under Assumption~\ref{asum:4}, and Equations~\eqref{ec:sigmavv} and~\eqref{eq:sar_aggregated} , we obtain that:
\begin{align}
    \pmb{\Sigma}_{\mathbf{y}}&=\mbox{Cov}(\mathbf{C}\mathbf{v})\nonumber,\\
    &=\mathbf{C}\pmb{\Sigma}_{\mathbf{v}}\mathbf{C}^\top \nonumber,\\
    &= \mathbf{C}\left(\pmb{\Sigma}_{\mathbf{u}}\otimes\left(\mathbf{A}^\top\mathbf{A}\right)^{-1}\right)\mathbf{C}^\top.  \label{sigmaYB}
\end{align}

Let $\pmb{\mu}_{\mathbf{v}}=\mathbb{E}(\mathbf{v})=\left(\mathbb{I}_T \otimes \mathbf{A}^{-1}\right)\mathbf{X}\pmb{\beta}$,  $\pmb{\mu}_{\mathbf{y}}=\mathbf{C}\left(\mathbb{I}_T \otimes \mathbf{A}^{-1}\right)\mathbf{X}\pmb{\beta}$, and $\mathbf{e}=\mathbf{C}\left(\mathbb{I}_T \otimes \mathbf{A}^{-1}\right)\mathbf{u}$, it follows from Equation~\eqref{eq:sar_aggregated} that 

\begin{align*}
    \mathbf{y} &=\pmb{\mu}_{\mathbf{y}}+\mathbf{e}
\end{align*}
and we obtain that $\mathbb{E}(\mathbf{e})=\mathbf{0}$ and $  \pmb{\Sigma}_{\mathbf{y}}=\mbox{Cov}(\mathbf{e})$. 
\begin{lemma}\label{lemma:invertibility_SigmaY}
Let $k_\rho=\mathbf{c}^\top\left(\mathbf{A}^\top\mathbf{A}\right)^{-1}\mathbf{c}$, $\tilde{\omega}_{t}=\frac{t\pi}{T+1}$, $ t=1,\ldots,T$ and $\lambda_t(\mathbf{A})$ the $t$-th eigenvalue of a matrix $\mathbf{A}$. Under Assumptions~\ref{asum:1}-\ref{asum:4}, $\pmb{\Sigma}_{\mathbf{y}}$ defined in Equation~\eqref{sigmaYB} satisfies that:
\begin{enumerate}
    \item Exists $\omega_t$ such that $\tilde{\omega}_{t-1}<\omega_t<\tilde{\omega}_{t}$, and the eigenvalues of $\pmb{\Sigma}_{\mathbf{y}}$ are given by
    \begin{equation*}
        \lambda_t(\pmb{\Sigma}_{\mathbf{y}})
    = 
    \frac{k_\rho\sigma^2}{\,1+ \phi^2 - 2\phi \cos\!\left(\omega_t\right) \,},
    \end{equation*}
    \item $\pmb{\Sigma}_{\mathbf{y}}$ is positive definite.
    \item Exists a matrix $\mathbf{R}$ of dimension $T\times T$ and $\mathbf{M}=\mathbf{C}\left(\mathbf{R} \otimes \mathbf{A}^{-1}\right)$, of dimension $T\times nT$ such that $\pmb{\Sigma}_{\mathbf{y}}=\sigma^2\mathbf{M}\mathbf{M}^\top$
\end{enumerate}
\end{lemma}
\begin{proof}
See Supplementary File 1
\end{proof}
To establish the basic properties of the estimators and to derive the likelihood function in a tractable form,  we begin under a strong distributional assumption on the disturbance term. 
\begin{assumption}\label{asum:5}
    The $\{\epsilon_{it}\}\sim \mathcal{N}(0, \sigma^2)$ for $i=1, \ldots,n$ and $t=1,\ldots,T$ with $\sigma^2<\infty$.
\end{assumption}
This assumption, though restrictive, provides a convenient starting point for the theoretical analysis and allows us to derive closed–form expressions for the estimators and their sampling properties. 
More general error structures—allowing non–Gaussian tails—will be considered later. 
Under Assumption~\ref{asum:5}, the vector of disturbances is normally distributed with zero mean and $\sigma^2$ variance. Since we assume the error vectors $\mathbf{u}_{i\bullet}$ are normally distributed, we can derive the corresponding marginal and conditional distributions of the aggregated and disaggregated series. These distributions provide a rigorous basis for estimating the latent disaggregated series $\mathbf{y}_{i\bullet}$ from the observed aggregate $\mathbf{y}$ and the explanatory variables $\mathbf{X}_{i\bullet}$.
\begin{lemma}\label{givemeanormal}  
Under Assumptions~\ref{asum:2}-\ref{asum:5},
\begin{enumerate}
\item The distributions of $\mathbf{v}$, $\mathbf{y}$, and $\mathbf{v} \mid \mathbf{y}$ are given by:
\begin{align}         
\mathbf{v} &\sim \mathcal{N}_{nT}\left( \pmb{\mu}_{\mathbf{v}}, \pmb{\Sigma}_{\mathbf{v}} \right)\nonumber\\
\mathbf{y} &\sim \mathcal{N}_{T}\left( \pmb{\mu}_{\mathbf{y}}, \pmb{\Sigma}_{\mathbf{y}} \right)\label{eq:distry}\\
\mathbf{v}\mid \mathbf{y} &\sim \mathcal{N}_{nT}\left( \pmb{\mu}_{\mathbf{v}} +\pmb{\Sigma}_{\mathbf{v}}\mathbf{C}^\top\pmb{\Sigma}_{\mathbf{y}}^{-1}(\mathbf{y}-\pmb{\mu}_{y}) ,\; \pmb{\Sigma}_{\mathbf{v}}- \pmb{\Sigma}_{\mathbf{v}}\mathbf{C}^\top\pmb{\Sigma}_{\mathbf{y}}^{-1}\mathbf{C}\pmb{\Sigma}_{\mathbf{v}} \right)\label{eq:distrvgiveny}
\end{align}
\item Let $\mathbf{v}=\left(\mathbf{v}_{(1:b)}^\top, \mathbf{v}_{(b+1:T)}^\top\right)^\top$ where $\mathbf{v}_{(1:b)}$ is the vector with the first $b$ periods of time, and  $\mathbf{v}_{(b+1:T)}$ be the remaining $T-b$ periods. Let $\mathbf{C}_{11}=(\mathbb{I}_{b}\otimes \mathbf{c}^\top)$, $\mathbf{C}_{22}=(\mathbb{I}_{T-b}\otimes \mathbf{c}^\top)$, $\mathbf{C}_{1}=\left(\mathbf{C}_{11}: \mathbf{0}\right)$, $\mathbf{C}_{2}=\left(\mathbf{C}_{22}: \mathbf{0}\right)$ then we obtain
\begin{align}
    \mathbf{C} &= \begin{pmatrix}
\mathbf{C}_{11}& \mathbf{0}\\
\mathbf{0} & \mathbf{C}_{22}
\end{pmatrix}=\begin{pmatrix}
\mathbf{C}_{1}\\
\mathbf{C}_{2}
\end{pmatrix}\\
\mathbf{y}_{(1:b)}& = \mathbf{C}_1\mathbf{v} = \mathbf{C}_{11}\mathbf{v}_{(1:b)} =(\mathbb{I}_{b}\otimes \mathbf{c}^\top)\mathbf{v}_{(1:b)} \\
\mathbf{y}_{(b+1:T)} &= \mathbf{C}_2\mathbf{v} = \mathbf{C}_{22}\mathbf{v}_{(b+1:T)} = (\mathbb{I}_{T-b}\otimes \mathbf{c}^\top)\mathbf{v}_{(b+1:T)},
\end{align}
and let $\pmb{\mu}_{\mathbf{v}(1:b)}=\mathbb{E}\left(\mathbf{v}_{(1:b)}\right)$, $\pmb{\mu}_{\mathbf{v}(b+1:T)}=\mathbb{E}\left(\mathbf{v}_{(b+1:T)}\right)$ the corresponding partitioned expected values of $\mathbf{v}_{(1:b)}$.  The covariance matrix can be partitioned as
\begin{align}
    \pmb{\Sigma}_{\mathbf{v}}&=\begin{pmatrix}
\pmb{\Sigma}_{\mathbf{v}11} &\pmb{\Sigma}_{\mathbf{v}12}\\
\pmb{\Sigma}_{\mathbf{v}21} &\pmb{\Sigma}_{\mathbf{v}22}
\end{pmatrix}
\end{align}
where $\pmb{\Sigma}_{\mathbf{v}11}$ is of size $nb\times nb$, $\pmb{\Sigma}_{\mathbf{v}12}=\pmb{\Sigma}_{\mathbf{v}21}^\top$ is of size $nb\times nb$, is of size $nb\times n(T-b)$, and $\pmb{\Sigma}_{\mathbf{v}22}$ is of size $n(T-b)\times n(T-b)$. Let $\pmb{\mu}_{\mathbf{y}(1:b)}=\mathbf{C}_{11}\pmb{\mu}_{\mathbf{v}(1:b)}$, and $\pmb{\mu}_{\mathbf{y}(b+1:T)}=\mathbf{C}_{22}\pmb{\mu}_{\mathbf{v}(b+1:T)}$, the next properties hold
\begin{align}
\mathbf{y}_{(1:b)} &\sim \mathcal{N}_{b}\left(\pmb{\mu}_{\mathbf{y}(1:b)},\,\mathbf{C}_{11}\pmb{\Sigma}_{\mathbf{v}11}\mathbf{C}_{12}^\top\right)\nonumber\\
\mathbf{y}_{(b+1:T)} &\sim \mathcal{N}_{T-b}\left(\pmb{\mu}_{\mathbf{y}(b+1:T)},\,\mathbf{C}_{22}\pmb{\Sigma}_{\mathbf{v}22}\mathbf{C}_{22}^\top\right)\nonumber\\
\begin{pmatrix}
\mathbf{v}_{(1:b)}\\
\mathbf{y}_{(b+1:T)}
\end{pmatrix}
&\sim
\mathcal{N}_{nb+T-b}\left(
\begin{pmatrix}
\pmb{\mu}_{\mathbf{v}(1:b)}\\
\pmb{\mu}_{\mathbf{y}(b+1:T)}
\end{pmatrix},
\begin{pmatrix}
\pmb{\Sigma}_{\mathbf{v}11} &\pmb{\Sigma}_{\mathbf{v}12}\mathbf{C}_{22}^\top\\
\mathbf{C}_{22}\pmb{\Sigma}_{\mathbf{v}12}& \mathbf{C}_{22}\pmb{\Sigma}_{\mathbf{v}22}\mathbf{C}_{22}^\top
\end{pmatrix}
\right)\\
\mathbf{v}_{(b+1:T)}\mid \mathbf{v}_{(1:b)},\mathbf{y}_{(b+1:T)}&\sim 
\mathcal{N}_{T-b}\left(
\pmb{\mu}_{\mathbf{v}(b+1:T)} + \mathbf{G}_{1}\mathbf{G}_{2}^{-1}
\begin{pmatrix}
\mathbf{v}_{(1:b)}-\pmb{\mu}_{\mathbf{v}(1:b)}\\
\mathbf{y}_{(b+1:T)}-\pmb{\mu}_{\mathbf{y}(b+1:T)}
\end{pmatrix},
\pmb{\Sigma}_{\mathbf{v}22} - \mathbf{G}_{1}\mathbf{G}_{2}^{-1}\mathbf{G}_{1}\right),
\end{align}
where 
\begin{align*}
    \mathbf{G}_{1}&=\begin{pmatrix}
        \pmb{\Sigma}_{\mathbf{v}21}&\pmb{\Sigma}_{\mathbf{v}22}\mathbf{C}_{22}^\top
    \end{pmatrix}\\
    \mathbf{G}_{2}&=\begin{pmatrix}
\pmb{\Sigma}_{\mathbf{v}11} &\pmb{\Sigma}_{\mathbf{v}12}\mathbf{C}_{22}^\top \\
\mathbf{C}_{22}\pmb{\Sigma}_{\mathbf{v}21} &\mathbf{C}_{22}\pmb{\Sigma}_{\mathbf{v}22}\mathbf{C}_{22}^\top 
\end{pmatrix}
\end{align*}
\end{enumerate}
\end{lemma}
\begin{proof}
See Supplementary File 1
\end{proof}
Having established the model structure and its theoretical properties, we now turn to the estimation stage. The following section describes the procedures used to estimate the model parameters, including the treatment of serial correlation, parameter constraints, and the evaluation of estimation uncertainty.
\section{Estimation}
We study the estimability conditions for each parameter in the model proposed in Equation~\eqref{eq:sar_aggregated}. We then describe the estimation procedure and derive the corresponding asymptotic inference results. Finally, we obtain predictors of the disaggregated series together with their variance–covariance matrices.

\subsection{Estimability conditions}
We will make some additional assumptions about the explanatory variable matrix and the vector of their effects.
\begin{assumption}\label{asum:6}
    The $\lim_{T\to \infty} \frac{1}{T}\mathbf{X}^\top \mathbf{X}$ exists and is nonsingular.
\end{assumption}
Assumption~\ref{asum:6} imposes mild regularity conditions on the design matrix $\mathbf{X}$, ensuring that the regressors are uniformly bounded and that their sample moments converge to finite, nonsingular limits as $T$ grows. 
This condition is standard in large–sample analysis and guarantees that the information about $\pmb{\beta}$ accumulates at a regular rate, preventing collinearity and degenerate asymptotic covariance structures.
\begin{assumption}\label{asum:7}
The matrix $\left(\mathbf{C}\left(\mathbb{I}_T \otimes \mathbf{A}^{-1}\right)\mathbf{X}:\mathbf{C}\left(\mathbb{I}_T \otimes \mathbf{A}^{-1}\mathbf{W}\mathbf{A}^{-1}\right)\mathbf{X} \pmb{\beta}\right)$ has full column rank, that is, the $k+1$ columns are linearly independent.
\end{assumption}
Assumption~\ref{asum:7} is a natural translation of Assumption 8 of \cite{lee2004asymptotic} in the context of our model. This assumption ensures that both $\pmb{\beta}$ and $\rho$ are identifiable. 

This condition is generally satisfied when the number of time periods $T$ greatly exceeds the number of parameters $k+1$, i.e., $T>>k+1$. Intuitively, each time block provides an independent observation of the effect of the spatial operator embedded in $\mathbf{A}^{-1}$ acting on the regressors $\mathbf{X}_{\bullet t}$.
Hence, by Theorem~\ref{givemeanormal} the density function of $\mathbf{y}$ can be written as:
\begin{align}\label{verYagre}
   f_{\mathbf{y}}(\mathbf{z};\pmb{\theta})
& = (2\pi)^{-T/2} |\pmb{\Sigma}_{\mathbf{y}}|^{-1/2}
\exp\left\{
  -\frac{1}{2}
  (\mathbf{z} - \pmb{\mu}_{\mathbf{y}}  )^\top
  \pmb{\Sigma}_{\mathbf{y}}^{-1}
  (\mathbf{z} - \pmb{\mu}_{\mathbf{y}}  )
\right\}.
\end{align}
where $\pmb{\Sigma}_{\mathbf{y}}$ is defined in Equation~\eqref{sigmaYB}.
\begin{theorem}\label{the:unique} 
 Let $\pmb{\theta} = (\pmb{\beta}^\top, \rho, \phi, \sigma^2)^\top$ the parameters of interest. Under Assumptions~\ref{asum:4}--\ref{asum:7}, the parameter vector $\pmb{\theta}$ is globally identifiable in  Equation~\eqref{verYagre}.
\end{theorem}
\begin{proof}
   See Supplementary File 1
\end{proof}
\subsection{Maximum likelihood estimation}
The parameters of interest are $\pmb{\theta} = (\pmb{\beta}^\top, \rho, \phi, \sigma^2)^\top$ and by Lemma~\ref{givemeanormal} the log-likelihood function is
\begin{equation}
\label{eq:loglik}
\ell(\pmb{\theta})
= -\frac{T}{2}\log(2\pi)
  - \frac{1}{2}\log|\pmb{\Sigma}_{\mathbf{y}}|
  - \frac{1}{2}
  (\mathbf{y} - \pmb{\mu}_{\mathbf{y}}  )^\top
  \pmb{\Sigma}_{\mathbf{y}}^{-1}
  (\mathbf{y} - \pmb{\mu}_{\mathbf{y}}  ).
\end{equation}

Conditioned on $(\rho,\phi,\sigma^2)$, 
the generalized least squares (GLS) estimator of $\pmb{\beta}$ is obtained by maximizing $\ell(\pmb{\theta})$ with respect to $\pmb{\beta}$, 
which yields
\begin{align}
\widehat{\pmb{\beta}}
&= \left(\mathbf{X}^\top \left(\mathbb{I}_T \otimes \mathbf{A}^{-1}\right)^\top\mathbf{C}^\top\pmb{\Sigma}_{\mathbf{v}}^{-1}\mathbf{C}\left(\mathbb{I}_T \otimes \mathbf{A}^{-1}\right)\mathbf{X}\right)^{-1}
   \mathbf{X}^\top \left(\mathbb{I}_T \otimes \mathbf{A}^{-1}\right)^\top\mathbf{C}^\top\pmb{\Sigma}_{\mathbf{v}}^{-1}\mathbf{y}.
\label{betasar}
\end{align}

Substituting~\eqref{betasar} into~\eqref{eq:loglik} and ignoring constants independent of $(\rho, \phi, \sigma^2)$, we obtain the concentrated log-likelihood function:
\begin{equation}
\label{eq:qlik}
Q(\rho, \phi, \sigma^2)
= -\frac{1}{2}\log|\pmb{\Sigma}_{\mathbf{y}}|
  -\frac{1}{2}
  (\mathbf{y} - \pmb{\mu}_{\mathbf{y}}  )^\top
  \pmb{\Sigma}_{\mathbf{y}}^{-1}
  (\mathbf{y} - \pmb{\mu}_{\mathbf{y}}  ),
\end{equation}
with $\pmb{\mu}_{\mathbf{y}}  = \mathbf{C}\left(\mathbb{I}_T \otimes \mathbf{A}^{-1}\right)\mathbf{X}\widehat{\pmb{\beta}}$.

Finally, the maximum likelihood estimators of the parameters are defined as
\begin{equation}
(\widehat{\rho}, \widehat{\phi}, \widehat{\sigma}^2)
= \argmax_{(\rho, \phi, \sigma^2) \in (-1,1)^2\times \mathbb{R}^+ } 
Q(\rho, \phi, \sigma^2),
\label{rhosar}
\end{equation}
where $(-1,1)^2\times \mathbb{R}^+$ denotes the admissible parameter space ensuring the positive definiteness of $\pmb{\Sigma}_{\mathbf{y}}$.

Once $(\widehat{\rho}, \widehat{\phi}, \widehat{\sigma}^2)$ are obtained, 
the corresponding estimator of $\pmb{\beta}$ is given by substituting these estimates into~\eqref{betasar}. 

\begin{remark}
    The finiteness of the third--order partial derivatives of the log--likelihood function follows from the smooth parametric dependence of both the log--determinant term and the quadratic form, together with the compactness and moment conditions imposed in the paper. Under Assumptions~\ref{asum:2} and~\ref{asum:3}, the covariance matrix $\Sigma_y(\theta)$ is symmetric positive definite for all $\theta$ in a compact subset of the admissible parameter space, and its elements depend smoothly on $\theta$. Standard results from matrix calculus imply that $\log|\Sigma_y(\theta)|$ is three times continuously differentiable, with derivatives expressed in terms of traces involving $\Sigma_y^{-1}(\theta)$ and its partial derivatives. Since $\Sigma_y(\theta)$ is uniformly nonsingular on the compact parameter space and all its partial derivatives up to third order are uniformly bounded, the third--order derivatives of the log--determinant are uniformly bounded and therefore admit finite expectations.  Similarly, the quadratic form $(y-\mu_y(\theta))^\top \Sigma_y^{-1}(\theta) (y-\mu_y(\theta))$ is a smooth function of $\theta$, whose third--order derivatives can be written as finite sums of terms involving bounded derivatives of $\mu_y(\theta)$ and $\Sigma_y^{-1}(\theta)$ premultiplied and postmultiplied by the disturbance vector. By Assumption~1, the disturbances possess finite moments of order strictly greater than four, which ensures that the expectations of all such terms are finite. Consequently, the third--order partial derivatives of the log--likelihood are well defined, continuous, and dominated by integrable functions uniformly in a neighborhood of the true parameter. These properties verify the standard regularity conditions required for classical maximum likelihood and quasi--maximum likelihood asymptotic theory.
\end{remark}

First we prove a technical result. 
\begin{lemma}\label{lem:quadra}
Let $\mathbf{M}$ defined in Lemma~\ref{lemma:invertibility_SigmaY}, and $   \mathbf{e}=\mathbf{y}-\pmb{\mu}_{\mathbf{y}}  =\mathbf{C}\left(\mathbb{I}_T \otimes \mathbf{A}^{-1}\right) \mathbf{u}=\mathbf{M}\pmb{\epsilon}$ with
    $\pmb{\epsilon}=(  \epsilon_{11},\epsilon_{21},\cdots,\epsilon_{n1},\epsilon_{12}, \cdots,\epsilon_{n2}, \cdots,\epsilon_{nT})^\top$, and let $\mathbf{P}$ and $\mathbf{L}$ symmetric matrices of size $T\times T$, and $\mathbf{r}$ a vector of size $T$, $\gamma_1$ the skewness coefficient  and $\gamma_2$ the kurtosis coefficient of $\epsilon_{it}$ defined by
    \begin{align}\nonumber
       \gamma_1&=\frac{\mathbb{E}\left(\epsilon_{it}^3\right)}{\mathbb{E}\left(\epsilon_{it}^2\right)^\frac{3}{2}}, \qquad \gamma_2=\frac{\mathbb{E}\left(\epsilon_{it}^4\right)}{\mathbb{E}\left(\epsilon_{it}^2\right)^\frac{4}{2}}-3. 
    \end{align}
Under Assumptions ~\ref{asum:3}-\ref{asum:5} the next properties hold
\begin{align}
    &\mathbb{E}(\mathbf{e})=\mathbf{0}\label{epsilon0}\\
    & \mathbb{E}(\mathbf{e} \mathbf{e}^\top) = \sigma^2 \mathbf{M}\mathbf{M}^\top =\pmb{\Sigma}_{\mathbf{y}} \label{epsilon1}\\
    &\mathbb{E}(\mathbf{e}^\top\mathbf{L} \mathbf{e}) = \mbox{tr}(\mathbf{L}\pmb{\Sigma}_{\mathbf{y}}) \label{epsilon2}\\
   & \mathbb{E}(\mathbf{r}^\top \mathbf{e}\mathbf{e}^\top \mathbf{P}\mathbf{e}) =\gamma_1\sigma^3(\mathbf{r}^\top \mathbf{M}) \mbox{diag}(\mathbf{M}^\top \mathbf{PM})\label{epsilon3}\\
     &\mathbb{E}(\mathbf{e}^\top \mathbf{L} \mathbf{e}\mathbf{e}^\top \mathbf{P}\mathbf{e}) =\mbox{tr}(\mathbf{L}\mathbf{\Sigma_Y})\mbox{tr}(\mathbf{P}\mathbf{\Sigma_Y})+2\mbox{tr}(\mathbf{L}\mathbf{\Sigma_Y}\mathbf{P}\mathbf{\Sigma_Y})\nonumber\\
    &+\gamma_2\sigma^4\sum_{i=1}^{nT} (\mathbf{M}^\top\mathbf{LM})_{i, i}(\mathbf{M}^\top\mathbf{PM})_{i, i}\label{epsilon4}
\end{align}   
\end{lemma}
\begin{proof}
    See Supplementary File 1
\end{proof}


The next theorem provides the asymptotic properties of maximum-likelihood estimators.

\begin{theorem}\label{the1Norm}
Under Assumptions~\ref{asum:2}-\ref{asum:7}, the estimator obtained in Equations~\eqref{betasar},~\eqref{rhosar} satisfies that:
    \begin{equation}\label{normalte1}
        \sqrt{T}\left(\widehat{\pmb{\theta}}-\pmb{\theta}\right) \xrightarrow[T\to \infty]{d} \mathcal{N}_{k+3}\left(\mathbf{0}, \pmb{\Sigma}_{\theta}^{-1}\right)
    \end{equation}
    where
\begin{align}
      \pmb{\Sigma}_{\theta}&=-\lim_{T\to\infty}\mathbb{E}\left(\frac{\partial^2 \ln L(\theta)}{\partial\pmb{\theta}\partial\pmb{\theta}^\top}\right)=-\lim_{T\to\infty}\pmb{\Sigma}_{\pmb{\theta},T}\label{te1Sigma},
\end{align}
\begin{align}
\pmb{\Sigma}_{\pmb{\theta},T}&=\begin{pmatrix}
            \tilde{\mathbf{X}}^\top\pmb{\Sigma}_{\mathbf{y}}^{-1} \tilde{\mathbf{X}}&\mathbf{0} &\mathbf{0} & \tilde{\mathbf{X}}^\top\pmb{\Sigma}_{\mathbf{y}}^{-1}\left(\frac{\partial\pmb{\mu}_{\mathbf{y}}  }{\partial\rho} \right)\\
            0&\frac{T}{2\sigma^4} & \frac{1}{2\sigma^2}\mbox{tr}\left(\mathbf{Q}_{\phi}\right) & \frac{1}{2\sigma^2}\mbox{tr}(\mathbf{Q}_{\rho})\\
           0&\frac{1}{2\sigma^2} \mbox{tr}\left(\mathbf{Q}_{\phi}\right) & \frac{1}{2}\mbox{tr}\left(\mathbf{Q}_{\phi}^2\right) &\frac{1}{2}\mbox{tr}(\mathbf{Q}_{\phi}\mathbf{Q}_{\rho})\\
            \left(\frac{\partial\pmb{\mu}_{\mathbf{y}}  }{\partial\rho} \right)^\top\pmb{\Sigma}_{\mathbf{y}}^{-1}\tilde{\mathbf{X}}&\frac{1}{2\sigma^2}\mbox{tr}(\mathbf{Q}_{\rho}) & \frac{1}{2}\mbox{tr}(\mathbf{Q}_{\phi}\mathbf{Q}_{\rho}) & \frac{1}{2}\mbox{tr}(\mathbf{Q}_{\rho}^2)+\left(\frac{\partial \pmb{\mu}_{\mathbf{y}}  }{\partial\rho}\right)^\top\mathbf{\Sigma_Y}^{-1}\left(\frac{\partial \pmb{\mu}_{\mathbf{y}}  }{\partial\rho}\right)\\
        \end{pmatrix}\label{te1SigmaTT},\\
        \tilde{\mathbf{X}}&=\mathbf{C}\left(\mathbb{I}_T \otimes \mathbf{A}^{-1}\right)\mathbf{X}, \;\mathbf{Q}_{\phi}=\pmb{\Sigma}_{\mathbf{y}}^{-1}\frac{\partial \pmb{\Sigma}_{\mathbf{y}}}{\partial\phi}, \;\mathbf{Q}_{\rho}=\pmb{\Sigma}_{\mathbf{y}}^{-1}\frac{\partial \pmb{\Sigma}_{\mathbf{y}}}{\partial\rho} \nonumber
    \end{align}
\end{theorem}
\begin{proof}
   See Supplementary File 1
\end{proof}

Since Lemma~\ref{givemeanormal} implies the normal distribution of the vector $\mathbf{v}$, and the conditional distribution of $\mathbf{v}\mid \mathbf{y}$, we derive, an estimator for the disaggregated series as
\begin{align}\label{disagregated}
\widehat{\mathbf{v}}\mid \mathbf{y} &= \widehat{\pmb{\mu}}_\mathbf{v} +\widehat{\pmb{\Sigma}_{\mathbf{v}}}\widehat{\mathbf{C}}^\top\widehat{\pmb{\Sigma}}_{\mathbf{y}}^{-1}(\mathbf{y}-\widehat{\pmb{\mu}}_\mathbf{y}).
\end{align}
For obtain an estimator for the variance of $\hat{\mathbf{v}}\mid \mathbf{y}$, we using the Delta's method.
\begin{lemma}\label{lem:deltaa}
  Let $\psi:\mathbb{D}\subset \mathbb{R}^{k+3}\to \mathbb{R}^{nT}$ a differentiable an bounded function, if $\sqrt{T}(\hat{\pmb{\theta}}-\pmb{\theta})\to \mathcal{N}_{k+3}(\mathbf{0},\pmb{\Sigma}_{\pmb{\theta}})$ then
\begin{equation}
    \sqrt{T}\left(\psi\left(\hat{\pmb{\theta}}\right)-\psi\left(\pmb{\theta}\right)\right)\to \mathcal{N}_{k+3}\left(\mathbf{0},\left(\frac{\partial \psi\left(\pmb{\theta}\right)}{\partial\pmb{\theta}}\right)\pmb{\Sigma}_{\pmb{\theta}}\left(\frac{\partial \psi\left(\pmb{\theta}\right)}{\partial\pmb{\theta}}\right)^\top\right)
\end{equation}
\end{lemma}
\begin{proof}
    See Theorem 3.9.4 of \cite[pp.~374]{van1996weak}
\end{proof}
Using Theorem~\ref{the1Norm} and Lemma~\ref{lem:deltaa}
we obtain that for $T$ large, the variance of $\widehat{\mathbf{v}}\mid \mathbf{y}$ is given by
\begin{equation}\label{eq:var_model}
    \mbox{Var}(\widehat{\mathbf{v}}\mid \mathbf{y})
    =\left(\frac{\partial (\widehat{\mathbf{v}}\mid \mathbf{y})}{\partial \pmb{\theta}}\right) \pmb{\Sigma}_{\pmb{\theta}}^{-1} \left(\frac{\partial(\widehat{\mathbf{v}}\mid \mathbf{y})}{\partial \pmb{\theta}}\right)^\top
\end{equation}
where $\pmb{\Sigma}_{\pmb{\theta}}$ can be obtained from Equation~\eqref{te1SigmaTT}. These variance expressions allow the computation of the spatial margins of error for each disaggregated unit. 
\subsection{Quasi Maximum likelihood estimation}

While Theorem~\ref{the1Norm} provides the asymptotic behavior of the MLE under strict normality, Assumption~\ref{asum:5} may be too restrictive in empirical settings. 
Next, under Assumption~\ref{asum:1}, we show that similar results hold 
for the quasi–maximum likelihood estimators.
\begin{remark}
  Under Assumptions~\ref{asum:1} and~\ref{asum:3} the parameter space for the model is defined as 
\begin{align*}
\pmb{\Theta} = (-1,1)\times(-1,1)\times\mathbb{R}_{+},
\end{align*}
where $\rho$ and $\phi$ are constrained to the open interval $(-1,1)$ to ensure stationarity of the spatial and temporal processes, and $\sigma^{2}>0$ is a variance parameter. However, this space is not compact, as it is neither closed nor bounded. To apply standard asymptotic theory for quasi-maximum likelihood estimation (QMLE), the parameter space must be compact. Therefore, we restrict the parameter space to a compact subset:
\begin{align*}
\pmb{\Theta} _{c} = [-\rho_{\max},\,\rho_{\max}]
\times[-\phi_{\max},\,\phi_{\max}]
\times[\sigma^{2}_{\min},\,\sigma^{2}_{\max}],
\end{align*}
where $0<\rho_{\max}<1$, $0<\phi_{\max}<1$, and $0<\sigma^{2}_{\min}<\sigma^{2}_{\max}<\infty$. 
This ensures that the space is closed and bounded, hence compact. The true parameters are assumed to lie in the interior of $\pmb{\Theta} _{c}$, which is a reasonable practical assumption since stationarity requires $|\rho|<1$ and $|\phi|<1$, and the variance $\sigma^{2}$ is positive and finite. All asymptotic results, including the consistency and asymptotic normality of the QMLE, are established under this compact parameter space.
The constants $\rho_{\max}$, $\phi_{\max}$, $\sigma^{2}_{\min}$, and $\sigma^{2}_{\max}$ are chosen to be arbitrarily close to the theoretical boundaries (e.g., $\rho_{\max}=0.999$ and $\sigma^2_{max}=\sigma^{-2}_{min}=10^{16})$ to avoid affecting the estimation in practice.
\end{remark}
Before proving the main theorem for the quasi-maximum likelihood estimation, we need a set of properties that will be established in the following lemma.
\begin{lemma}\label{lemma:definitepositive}
Under Assumptions~\ref{asum:1}-\ref{asum:4} and~\ref{asum:6}-\ref{asum:7}, $\pmb{\Sigma}_{\pmb{\theta},T}$ defined in Theorem~\ref{the1Norm} is positive definite.
\end{lemma}
\begin{proof}
    See Supplementary File 1
\end{proof}
\begin{theorem}\label{the1}
Without Assumption~\ref{asum:5}, if Assumptions~\ref{asum:1}-\ref{asum:4},~\ref{asum:6}-\ref{asum:7} are true, the estimator obtained in Equations~\eqref{betasar},~\eqref{rhosar} satisfies that:
    \begin{equation}\label{normalte2}
       \sqrt{T}\left(\widehat{\pmb{\theta}}-\pmb{\theta} \right)\xrightarrow[T\to \infty]{d} \mathcal{N}_{k+3}\left(\mathbf{0}, \pmb{\Sigma}_{\theta}^{-1}+\pmb{\Sigma}_{\theta}^{-1}\mathbf{\Delta}\pmb{\Sigma}_{\theta}^{-1}\right)
    \end{equation}
    where $\pmb{\Sigma}_\theta$ is defined in Equation~\eqref{te1SigmaTT}, 
    \begin{align}
        \mathbf{\Delta}_{\theta} &=\lim_{T\to\infty} \pmb{\Delta}_{\theta,T}\label{te1Delta}\\
        \pmb{\Delta}_{\theta,T} &=\begin{pmatrix}
            0&\mathcal{K}_2 & \mathcal{K}_3 & \mathcal{K}_4\\
            \mathcal{K}_2&\mathcal{K}_5 & \mathcal{K}_6 & \mathcal{K}_7\\
            \mathcal{K}_3&\mathcal{K}_6 & \mathcal{K}_8 & \mathcal{K}_9\\
            \mathcal{K}_4&\mathcal{K}_7 & \mathcal{K}_9 & \mathcal{K}_{10}\\
        \end{pmatrix}\label{kappas}
    \end{align}
    where,
    \begin{align*}
    \mathbf{P}_{\mathbf{M}}&=\mathbf{M}^\top(\mathbf{M}\mathbf{M}^\top)^{-1}\mathbf{M}, \; \mathbf{P}_{\phi}=\mathbf{M}^\top\pmb{\Sigma}_{\mathbf{y}}^{-1}\frac{\partial \pmb{\Sigma}_{\mathbf{y}}}{\partial\phi}\pmb{\Sigma}_{\mathbf{y}}^{-1}\mathbf{M},\\
    \mathbf{P}_{\rho}&=\mathbf{M}^\top\pmb{\Sigma}_{\mathbf{y}}^{-1}\frac{\partial \pmb{\Sigma}_{\mathbf{y}}}{\partial\rho}\pmb{\Sigma}_{\mathbf{y}}^{-1}\mathbf{M},\\
        \mathcal{K}_2&=\frac{1}{2}\gamma_1\sigma(\mathbf{X}^\top\left(\mathbb{I}_T \otimes \mathbf{A}^{-1}\right)^\top\mathbf{C}^\top\pmb{\Sigma}_{\mathbf{y}}^{-1}\mathbf{M})\mbox{diag}(\mathbf{P}_{\mathbf{M}}),\\
        \mathcal{K}_3 &= \frac{1}{2}\gamma_1\sigma^3(\mathbf{X}^\top\left(\mathbb{I}_T \otimes \mathbf{A}^{-1}\right)^\top\mathbf{C}^\top\pmb{\Sigma}_{\mathbf{y}}^{-1}\mathbf{M})\mbox{diag}(\mathbf{P}_{\phi}),\\
        \mathcal{K}_4 & = \frac{1}{2}\gamma_1\sigma^3(\mathbf{X}^\top\left(\mathbb{I}_T \otimes \mathbf{A}^{-1}\right)^\top\mathbf{C}^\top\pmb{\Sigma}_{\mathbf{y}}^{-1}\mathbf{M})\mbox{diag}(\mathbf{P}_{\rho}),\\
         \mathcal{K}_5 & = \frac{\gamma_2}{4\sigma^4}\sum_{i=1}^{nT}(\mathbf{P}_{\mathbf{M}})^2_{i,i},\;
          \mathcal{K}_6 = \frac{\gamma_2}{4}\sum_{i=1}^{nT} (\mathbf{P}_{\mathbf{M}})_{i, i}\left(\mathbf{P}_{\phi}\right)_{i, i},\\
           \mathcal{K}_7 & = \frac{\gamma_1 }{\sigma}\left(\left(\frac{\partial \pmb{\mu}_{\mathbf{y}}  }{\partial\rho}\right)^\top \pmb{\Sigma}_{\mathbf{y}}^{-1}\mathbf{M}\right) \mbox{diag}(\mathbf{P}_{\mathbf{M}})+\frac{\gamma_2}{4}\sum_{i=1}^{nT} (\mathbf{P}_{\mathbf{M}})_{i, i}\left(\mathbf{P}_{\rho}\right)_{i, i},\\
            \mathcal{K}_8 & = \frac{1}{4}\gamma_2\sigma^4\sum_{i=1}^{nT} (\mathbf{P}_{\phi})^2_{i, i},\\
             \mathcal{K}_9 & =\frac{\gamma_1}{\sigma}\left(\left(\frac{\partial \pmb{\mu}_{\mathbf{y}}  }{\partial\rho}\right)^\top \pmb{\Sigma}_{\mathbf{y}}^{-1}\mathbf{M}\right) \mbox{diag}(\mathbf{P}_{\mathbf{M}})+\frac{1}{4}\gamma_2\sigma^4\sum_{i=1}^{nT} (\mathbf{P}_{\phi})_{i, i}(\mathbf{P}_{\rho})_{i, i},\\
              \mathcal{K}_{10} & = \gamma_1\sigma\left(\left(\frac{\partial \pmb{\mu}_{\mathbf{y}}  }{\partial\rho}\right)^\top \pmb{\Sigma}_{\mathbf{y}}^{-1}\mathbf{M}\right) \mbox{diag}(\mathbf{P}_\rho)+\frac{1}{4}\gamma_2\sigma^4\sum_{i=1}^{nT} (\mathbf{P}_{\rho})^2_{i, i}
    \end{align*}
    Additionally, if $\epsilon_{it}\sim \mathcal{N}(0, \sigma^2)$, then, $\mathbf{\Delta}=\mathbf{0}$
\end{theorem}
\begin{proof}
    See Supplementary File 1
\end{proof}
This theorem guarantees that, even without normality in the errors, we still have estimators that are asymptotically normal, and whose variance can be obtained through a sandwich estimator using the third and fourth moments of the residuals. These two theorems provide a unified framework for disaggregating the series. The only remaining step is to propose estimators for the skewness and kurtosis, which are given below.
Although the components of $\pmb{\epsilon}_t$ are i.i.d. under Assumption~\ref{asum:1}, standardized higher moments are not generally preserved under aggregation. Let $q_\rho^\top=\mathbf{1}_n^\top \mathbf{A}^{-1}$, $r_t=e_t-\phi e_{t-1}=q_\rho^\top\pmb{\epsilon}_t$, then
\[
\operatorname{Skew}(r_t)
=
\gamma_1
\frac{\sum_{i=1}^n q_{\rho,i}^3}
     {\left(\sum_{i=1}^n q_{\rho,i}^2\right)^{3/2}},
\qquad
\operatorname{ExKurt}(r_t)
=
\gamma_2
\frac{\sum_{i=1}^n q_{\rho,i}^4}
     {\left(\sum_{i=1}^n q_{\rho,i}^2\right)^2}.
\]
Thus, using $\hat q=\hat{\mathbf{A}}^{-\top}\mathbf{1}_n$ and $\hat r_t=\hat e_t-\hat\phi\hat e_{t-1}$, we estimate
\[
\hat{\gamma}_1
=
\widehat{\operatorname{Skew}}(\hat r_t)
\frac{\left(\sum_i\hat q_i^2\right)^{3/2}}
     {\sum_i\hat q_i^3},
\qquad
\hat{\gamma}_2
=
\widehat{\operatorname{ExKurt}}(\hat r_t)
\frac{\left(\sum_i\hat q_i^2\right)^2}
     {\sum_i\hat q_i^4}.
\]
From Theorem~\ref{the1}, the dissagregation formula remains the same (Equation~\eqref{disagregated}), but the variance is
$${\mbox{Var}}({\pmb{\theta}})=\pmb{\Sigma}_{\theta}^{-1}+\pmb{\Sigma}_{\theta}^{-1}\mathbf{\Delta}\pmb{\Sigma}_{\theta}^{-1}.$$
Notice that the variance increases when Assumption~\ref{asum:5} does not hold. The methodology we have developed allows us to disaggregate series even when only the aggregate is known at all time points.
\subsection{Anchorage with $b$ first periods}
In this section, we address the problem when some initial periods of the disaggregated series are known. Therefore, we can leverage this information to improve the estimation of the parameters and the disaggregation of subsequent series. This is particularly useful in econometrics, since much information from small regions is often available only for earlier periods. Furthermore, in Equation~\eqref{eq:loglik}, the parameters $\rho$ and $\sigma^2$ are the most sensitive to being confounded in the variance-covariance matrix, as shown below. Therefore, having initial disaggregated information will help improve their estimation. The following lemmas shows that in $\pmb{\Sigma}_{\mathbf{y}}$, the parameters $\sigma^2$ and $\rho$ are indistinguishable.
\begin{lemma}\label{lemma:ArnauRaleigh}
   Let  $\mathbf{M}$ a positive definite and symmetric matrix $n\times n$, $\mathbf{x}$, and $\mathbf{z}\neq \mathbf{0}$ vectors of size $n$  then
   \begin{align*}
    \mathbf{x}^\top \mathbf{M}^{-1}\mathbf{x}\geq \frac{\left(\mathbf{x}^\top\mathbf{z}\right)}{\mathbf{z}^\top \mathbf{M}^{}\mathbf{z}}  
   \end{align*}
\end{lemma}
\begin{proof}
    See Supplementary File 1
\end{proof}
\begin{lemma}\label{aliasedrhosigma}
 Under Assumptions~\ref{asum:1} and~\ref{asum:3}, for all  $\sigma^2>0$, and $ \vert \rho \vert <1$, exists $ \tilde{\sigma}^2>0$, and $\vert\tilde{\rho}\vert<1$ such that $\rho\neq\tilde{\rho}$, and $\sigma^2\neq \tilde{\sigma}^2$ such that  $\pmb{\Sigma}_{\mathbf{y}}=\tilde{\pmb{\Sigma}}_{\mathbf{y}}$, with $\pmb{\Sigma}_{\mathbf{y}},\tilde{\pmb{\Sigma}}_\mathbf{y}$ as defined in Equation~\ref{sigmaYB} and evaluated at $(\rho, \phi, \sigma^2), (\tilde{\rho}, \phi, \tilde{\sigma}^2)$ respectively.   
\end{lemma}
\begin{proof}
    See Supplementary File 1
\end{proof}
Although the model is theoretically identifiable (Theorem~\ref{the:unique}), estimating $\rho$ and $\sigma^2$ simultaneously can cause numerical instability, especially when $T$ is small. Lemma~\ref{aliasedrhosigma} shows that small changes in $\rho$ can lead to large compensatory changes in $\sigma^2$, inflating standard errors and affecting optimizer convergence. To mitigate this, we use the first $b$ periods as an anchoring reference.
We define the vector $\mathbf{v}_{\mbox{anc}}$ which contains the first $b$ complete periods of each series, while the remaining periods are available only as aggregated totals—the information we use for this estimation as follows
\begin{align}
  \mathbf{v}_{\mbox{anc}}&= \begin{pmatrix} \mathbf{v}_{(1:b)} \\ \mathbf{y}_{(b+1:T)} \end{pmatrix}  
\end{align}
Using 5. of Lemma~\ref{givemeanormal} we obtain that 
\begin{align*}
   \mathbb{E}\left(\mathbf{v}_{\mbox{anc}}\right)&=\pmb{\mu}_{\mbox{anc}}= \begin{pmatrix} \pmb{\mu}_{\mathbf{v}(1:b)} \\ \pmb{\mu}_{\mathbf{y}(b+1:T)} \end{pmatrix}\begin{pmatrix}
    \mathbb{I}_b\otimes \mathbb{I}_n&\mathbf{0}\\
    \mathbf{0} & \mathbb{I}_{T-b}\otimes\mathbf{c}^\top
\end{pmatrix}\left(\mathbb{I}_T \otimes \mathbf{A}^{-1}\right)\mathbf{X}\pmb{\beta}\\
&
=\mathbf{C}_{\mbox{anc}}\mathbf{A}^{-1}\mathbf{X}\pmb{\beta}\\
\mbox{Var}\left(\mathbf{v}_{\mbox{anc}}\right)&=\mathbf{G}_2 =
\begin{pmatrix}
\pmb{\Sigma}_{\mathbf{v}11} &\pmb{\Sigma}_{\mathbf{v}12}\mathbf{C}_{22}^\top \\
\mathbf{C}_{22}\pmb{\Sigma}_{\mathbf{v}21} & \mathbf{C}_{22}\pmb{\Sigma}_{\mathbf{v}22}\mathbf{C}_{22}^\top
\end{pmatrix},\\
\mathbf{v}_{\mbox{anc}} &\sim \mathcal{N}_{nb+T-b}\big(\pmb{\mu}_{\mbox{anc}},\;\mathbf{G}_2\big).
\end{align*}

The log-likelihood for the anchorage vector $\mathbf{v}_{\mbox{anc}}$ is therefore
\begin{equation}\label{eq:loglik_obs_final}
\ell_{\mbox{anc}}(\pmb{\theta})
= -\tfrac{1}{2}\log\lvert \mathbf{G}_2 \rvert
  -\tfrac{1}{2}
  \big(\mathbf{v}_{\mbox{anc}} - \pmb{\mu}_{\mbox{anc}}\big)^\top
  \mathbf{G}_2^{-1}
  \big(\mathbf{v}_{\mbox{anc}} -\pmb{\mu}_{\mbox{anc}}\big),
\end{equation}

Conditionally on $\pmb{\theta}$, the estimator of $\pmb{\beta}$ (maximizer of~\eqref{eq:loglik_obs_final} w.r.t.\ $\pmb{\beta}$) has the closed form
\begin{equation}\label{betasardd}
\widehat{\pmb{\beta}}
= \left[
\mathbf{X}^\top \left(\mathbb{I}_T \otimes \mathbf{A}^{-1}\right)^\top
\mathbf{C}_{\mbox{anc}}^\top
\mathbf{G}_2^{-1}
\mathbf{C}_{\mbox{anc}}
\left(\mathbb{I}_T \otimes \mathbf{A}^{-1}\right)\mathbf{X}
\right]^{-1}
\,
\mathbf{X}^\top \left(\mathbb{I}_T \otimes \mathbf{A}^{-1}\right)^\top
\mathbf{C}_{\mbox{anc}}^\top
\mathbf{G}_2^{-1}
\mathbf{v}_{\mbox{anc}}.
\end{equation}

Substituting $\widehat{\pmb{\beta}}$ into~\eqref{eq:loglik_obs_final} and dropping additive constants independent of $\pmb{\theta}$ yields the concentrated (profile) log-likelihood
\begin{equation}\nonumber
Q_{\mbox{anc}}(\pmb{\theta})
= -\tfrac{1}{2}\log\lvert \mathbf{G}_2\rvert
  -\tfrac{1}{2}\big(\mathbf{v}_{\mbox{anc}}- \pmb{\mu}_{\mbox{anc}}\big)^\top
  \mathbf{G}_2^{-1}
  \big(\mathbf{v}_{\mbox{anc}}- \pmb{\mu}_{\mbox{anc}}\big),
\end{equation}
and the parameter estimators are obtained from
\begin{align}
\widehat{\pmb{\theta}} &= \arg\max_{\pmb{\theta}\in (-1,1)^2\times \mathbb{R}^+} Q_{\mbox{anc}}(\pmb{\theta}),\label{rhosardd}    
\end{align}
To obtain the variance and develop the asymptotic theory, we first prove the following lemma. We will leverage a property of the normal distribution that allows us to use the results already obtained in the previous sections.
\begin{lemma}\label{lem:fisher_decomp}
Let 
\[
\mathbf{v} = \begin{pmatrix} \mathbf{v}_1 \\ \mathbf{v}_2 \end{pmatrix} \sim 
\mathcal{N}\left( 
\begin{pmatrix} \pmb{\mu}_{\mathbf{v}(1:b)} \\ \pmb{\mu}_{\mathbf{v}(b+1:T)} \end{pmatrix}, 
\begin{pmatrix} \pmb{\Sigma}_{11} & \pmb{\Sigma}_{12} \\ 
                \pmb{\Sigma}_{21}& \pmb{\Sigma}_{22}
                \end{pmatrix} 
\right),
\]
where $\pmb{\theta}\in \pmb{\Theta}\subset \mathbb{R}^p$ is the parameter vector. 
Then the Fisher information matrix of $\theta$ can be decomposed as
\[
\mathcal{I}(\pmb{\theta}) = \mathcal{I}_{(\mathbf{v}_2)}(\pmb{\theta}) + \mathcal{I}_{(\mathbf{v}_1 \mid \mathbf{v}_2)}(\pmb{\theta}),
\]
where 
$$\mathcal{I}_{(\mathbf{v}_2)} (\pmb{\theta})= - \mathbb{E}\Big[\frac{\partial^2 \log f(\mathbf{v}_2; \theta)}{\partial  \pmb{\theta} \partial \theta^\top}\Big]$$ 
is the information from $\mathbf{v}_2$, and
$$\mathcal{I}_{(\mathbf{v}_1 \mid \mathbf{v}_2)}(\pmb{\theta}) = - \mathbb{E}\Big[\frac{\partial^2 \log f(\mathbf{v}_1 \mid \mathbf{v}_2; \theta)}{\partial  \pmb{\theta} \partial \theta^\top}\Big]$$
is the conditional information from $\mathbf{v}_1$ given $\mathbf{v}_2$.
\end{lemma}
\begin{proof}
    See Supplementary File 1
\end{proof}

By applying Lemma~\ref{lem:fisher_decomp} to our disaggregation problem, we obtain that the Fisher information for the parameters $(\pmb{\beta}, \rho, \phi, \sigma^2)$ can be written as the sum of two terms: the information provided by the aggregated vector $\mathbf{y}_{(b+1:T)}$ adapted from Theorems~\ref{the1Norm} under Assumption~\ref{asum:5} or Theorem~\ref{the1} under Assumption~\ref{asum:1}, respectively with $T-b$ times; and the conditional information provided by the observed series $\mathbf{v}_{(1:b)}$ (unaggregated) given $\mathbf{y}_{(b+1:T)}$. 
Additionaly, for considering the skewness and kurtosiswhen assumption~\ref{asum:5} are not true, the next lemma are necesary,
\begin{lemma}\label{lem:cumulants}
Let $\mathbf{X}=(X_1,\dots,X_p)^\top$ be a real random vector with finite moments up to order four.
Write $\mu_i=\mathbb{E}[X_i]$, $\tilde X_i = X_i-\mu_i$ and $\sigma_{ij}=\mbox{Cov}(X_i,X_j)$.
Denote by $\kappa_{ijk}=\mbox{cum}(X_i,X_j,X_k)$ and $\kappa_{ijkl}=\mbox{cum}(X_i,X_j,X_k,X_\ell)$
the joint cumulants of orders $3$ and $4$, respectively.
Then the following decompositions hold.
\begin{align*}
\mathbb{E}\big[\tilde X_i\tilde X_j\tilde X_k\big]
&= \kappa_{ijk}, \\
\mathbb{E}\big[X_i X_j X_k\big]
&= \mu_i\mu_j\mu_k
   + \mu_i\Sigma_{jk} + \mu_j\Sigma_{ik} + \mu_k\Sigma_{ij}
   + \kappa_{ijk}.\\
\mathbb{E}\big[\tilde X_i\tilde X_j\tilde X_k\tilde X_\ell\big]
&= \Sigma_{ij}\Sigma_{k\ell}
   + \Sigma_{ik}\Sigma_{j\ell}
   + \Sigma_{i\ell}\Sigma_{jk}
   + \kappa_{ijkl},\\
\mathbb{E}\big[X_i X_j X_k X_\ell\big]
&= \mu_i\mu_j\mu_k\mu_\ell\\
& + \mu_i\mu_j\Sigma_{k\ell}+\mu_i\mu_k\Sigma_{j\ell}+\mu_i\mu_\ell\Sigma_{jk}
       +\mu_j\mu_k\Sigma_{i\ell}+\mu_j\mu_\ell\Sigma_{ik}+\mu_k\mu_\ell\Sigma_{ij}\\
& + \mu_i\kappa_{jkl}+\mu_j\kappa_{ikl}+\mu_k\kappa_{ijl}+\mu_\ell\kappa_{ijk}\\
& + \Sigma_{ij}\Sigma_{k\ell}+\Sigma_{ik}\Sigma_{j\ell}+\Sigma_{i\ell}\Sigma_{jk}
       +\kappa_{ijkl}.
\end{align*} 
Moreover:
\begin{itemize}
  \item If $\mathbf{X}$ is multivariate Gaussian, then all joint cumulants of order $r\ge 3$ vanish:
  \[
    \kappa_{ijk}=0,\qquad \kappa_{ijkl}=0.
  \]
  \item In the non-Gaussian case, the tensors $\kappa_{ijk}$ and $\kappa_{ijkl}$ quantify, respectively, the joint skewness and joint excess-kurtosis (curtosis) and are precisely the additional terms that the Gaussian formulae omit.
\end{itemize}
\end{lemma}
\begin{proof}
    See \cite{jammalamadaka2006higher}. 
\end{proof}
With the above idea, we obtain the theorem that integrates Theorems~\ref{the1Norm} and~\ref{the1}, providing a unified framework for the spatial disaggregation of time series.
\begin{theorem}\label{corTotal}
Let $0< b <T$, under Assumptions~\ref{asum:1}-\ref{asum:4} and~\ref{asum:6}-\ref{asum:7}, the estimator obtained in Equations~\eqref{betasardd},~\eqref{rhosardd} satisfies that:
    \begin{equation}\label{normalte2}
     \sqrt{(T-b)+nb}\left(   \widehat{\pmb{\theta}}- \pmb{\theta}\right) \xrightarrow[T\to \infty]{d} \mathbf{N}_{k+3}\left(\mathbf{0}, \left(\pmb{\Sigma}_{\theta}+\pmb{\Sigma}_{b,\theta}\right)^{-1}+\left(\pmb{\Sigma}_{\theta}+\pmb{\Sigma}_{b,\theta}\right)^{-1}\left(\mathbf{\Delta}_{\theta,b}\right)\left(\pmb{\Sigma}_{\theta}+\pmb{\Sigma}_{b,\theta}\right)^{-1}\right)
    \end{equation}
    where $\pmb{\Sigma}_\theta$is defined in Equation~\eqref{te1SigmaTT} but evaluate with $T-b$ periods, and 
\begin{align}
        \pmb{\Sigma}_{b,\theta}&=-\lim_{T\to\infty}\mathbb{E}\left(\frac{\partial^2 \ln L(\theta)}{\partial\pmb{\theta}\partial\pmb{\theta}^\top}\mid \mathbf{y}_{(b+1:T)}\right)=-\lim_{T\to\infty}\left(\pmb{\Sigma}_{b,\pmb{\theta},T}\right)\label{te1Sigmb}, 
\end{align}    
\begin{align}
\pmb{\Sigma}_{b,\pmb{\theta},T}&=\begin{pmatrix}
            \mathbf{H}^\top \tilde{\pmb{\Sigma}}^{-1}\mathbf{H}&\mathbf{0} & \mathbf{H}^\top\tilde{\pmb{\Sigma}}^{-1}\frac{\partial\tilde{\pmb{\mu}} }{\partial \phi} &\mathbf{H}^\top\tilde{\pmb{\Sigma}}^{-1}\frac{\partial\tilde{\pmb{\mu}} }{\partial \rho}\\
            0&\frac{nb}{2\sigma^4} & \frac{1}{2\sigma^2}\mbox{tr}(\tilde{\mathbf{Q}}_{\phi}) & \frac{b}{2\sigma^2}\mbox{tr}(\tilde{\mathbf{Q}}_{\rho})\\
           \frac{\partial\tilde{\pmb{\mu}}^\top }{\partial \phi}\tilde{\pmb{\Sigma}}^{-1}\mathbf{H}&\frac{1}{2\sigma^2} \mbox{tr}(\tilde{\mathbf{Q}}_{\phi}) & \frac{1}{2}\mbox{tr}(\tilde{\mathbf{Q}}_{\phi}^2)+\frac{\partial\tilde{\pmb{\mu}}^\top}{\partial\phi}\tilde{\pmb{\Sigma}}^{-1}\frac{\partial\tilde{\pmb{\mu}}}{\partial\phi} &\frac{1}{2}\mbox{tr}(\tilde{\mathbf{Q}}_{\phi}\tilde{\mathbf{Q}}_{\rho})+\frac{\partial\tilde{\pmb{\mu}}^\top}{\partial\phi}\tilde{\pmb{\Sigma}}^{-1}\frac{\partial\tilde{\pmb{\mu}}}{\partial\rho}\\
           \frac{\partial\tilde{\pmb{\mu}}^\top }{\partial \rho}\tilde{\pmb{\Sigma}}^{-1}\mathbf{H}&\frac{1}{2\sigma^2}\mbox{tr}(\tilde{\mathbf{Q}}_{\rho}) & \frac{1}{2}\mbox{tr}(\tilde{\mathbf{Q}}_{\phi}\tilde{\mathbf{Q}}_{\rho})+\frac{\partial\tilde{\pmb{\mu}}^\top}{\partial\rho}\tilde{\pmb{\Sigma}}^{-1}\frac{\partial\tilde{\pmb{\mu}}}{\partial\phi} & \frac{1}{2}\mbox{tr}(\tilde{\mathbf{Q}}_{\rho}^2)+\frac{\partial\tilde{\pmb{\mu}}^\top}{\partial\rho}\tilde{\pmb{\Sigma}}^{-1}\frac{\partial\tilde{\pmb{\mu}}}{\partial\rho}\\
        \end{pmatrix}\label{te1SigmaTTb},
\end{align}
\begin{align}
    \mathbf{X}_1&=\begin{pmatrix}
        \mathbf{X}_{\bullet 1}\\
        \vdots\\
        \mathbf{X}_{\bullet b}
    \end{pmatrix}, \;  \mathbf{X}_2=\begin{pmatrix}
        \mathbf{X}_{\bullet (b+1)}\\
        \vdots\\
        \mathbf{X}_{\bullet T}
    \end{pmatrix},\; \mathbf{K}=\pmb{\Sigma}_{\mathbf{u}12}\pmb{\Sigma}_{\mathbf{u}22}^{-1}\otimes k_{\rho}^{-1}\left(\mathbf{A}^\top\mathbf{A}\right)^{-1}\mathbf{c},\nonumber\\
    \mathbf{H}&=(\mathbb{I}_b\otimes \mathbf{A}^{-1})\mathbf{X}_1-\big(\pmb{\Sigma}_{\mathbf{u}12}\pmb{\Sigma}_{\mathbf{u}22}^{-1}\otimes k_{\rho}^{-1}\left(\mathbf{A}^\top\mathbf{A}\right)^{-1}\mathbf{c}\mathbf{c}^\top\mathbf{A}^{-1})\mathbf{X}_2\nonumber\\
        \tilde{\pmb{\Sigma}}&=\pmb{\Sigma}_{\mathbf{u}11}\otimes \left(\mathbf{A}^\top\mathbf{A}\right)^{-1}-\pmb{\Sigma}_{\mathbf{u}12}\pmb{\Sigma}_{\mathbf{u}22}^{-1}\pmb{\Sigma}_{\mathbf{u}21}\otimes \left(k_\rho^{-1}\left(\mathbf{A}^\top\mathbf{A}\right)^{-1}\mathbf{c}\mathbf{c}^\top\left(\mathbf{A}^\top\mathbf{A}\right)^{-1}\right),\nonumber\\
        \tilde{\mathbf{Q}}_{\phi}&=\tilde{\pmb{\Sigma}}^{-1} \frac{\partial \tilde{\pmb{\Sigma}}}{\partial\phi}, \;\tilde{\mathbf{Q}}_{\rho}=\tilde{\pmb{\Sigma}}^{-1} \frac{\partial \tilde{\pmb{\Sigma}}}{\partial\rho}, \; \tilde{\pmb{\mu}}=\mathbf{H}\pmb{\beta}+\mathbf{K}\mathbf{y}_{(b+1:T)}.\nonumber
\end{align}
 with $\pmb{\Sigma}_{\mathbf{u}}$ partitioned as
 \begin{align*}
   \pmb{\Sigma}_{\mathbf{u}}&=\begin{pmatrix}
       \pmb{\Sigma}_{\mathbf{u}11}&\pmb{\Sigma}_{\mathbf{u}12}\\
       \pmb{\Sigma}_{\mathbf{u}21}&\pmb{\Sigma}_{\mathbf{u}22}
   \end{pmatrix} \\
   &= \frac{\sigma^2}{1 - \phi^2}
\begin{pmatrix}
1 & \phi & \cdots & \phi^{b-1} & \vline & \phi^b & \phi^{b+1} & \cdots & \phi^{T-1} \\
\phi & 1 & \cdots & \phi^{b-2} & \vline & \phi^{b-1} & \phi^b & \cdots & \phi^{T-2} \\
\vdots & \vdots & \ddots & \vdots & \vline & \vdots & \vdots & \ddots & \vdots \\
\phi^{b-1} & \phi^{b-2} & \cdots & 1 & \vline & \phi^1 & \phi^2 & \cdots & \phi^{T-b} \\
\hline
\phi^b & \phi^{b-1} & \cdots & \phi^1 & \vline & 1 & \phi & \cdots & \phi^{T-b-1} \\
\phi^{b+1} & \phi^b & \cdots & \phi^2 & \vline & \phi & 1 & \cdots & \phi^{T-b-2} \\
\vdots & \vdots & \ddots & \vdots & \vline & \vdots & \vdots & \ddots & \vdots \\
\phi^{T-1} & \phi^{T-2} & \cdots & \phi^{T-b} & \vline & \phi^{T-b-1} & \phi^{T-b-2} & \cdots & 1
\end{pmatrix}
 \end{align*}

\begin{align}
        \mathbf{\Delta}_{\theta,b} &=\lim_{T\to\infty} \pmb{\Delta}_{\theta,b,T}\label{te1Deltab}\\
        \pmb{\Delta}_{\theta,b,T} &=\begin{pmatrix}
            0&\tilde{\mathcal{K}}_2 & \tilde{\mathcal{K}}_3 & \tilde{\mathcal{K}}_4\\
            \tilde{\mathcal{K}}_2&\tilde{\mathcal{K}}_5 & \tilde{\mathcal{K}}_6 & \tilde{\mathcal{K}}_7\\
            \tilde{\mathcal{K}}_3&\tilde{\mathcal{K}}_6 & \tilde{\mathcal{K}}_8 & \tilde{\mathcal{K}}_9\\
            \tilde{\mathcal{K}}_4&\tilde{\mathcal{K}}_7 & \tilde{\mathcal{K}}_9 & \tilde{\mathcal{K}}_{10}\\
        \end{pmatrix}\label{kappasb}
\end{align}

\begin{align*}
    \tilde{\mathbf{M}}&=\mathbf{C}\left(\mathbb{I}_T \otimes \mathbf{A}^{-1}\right) \left(\mathbf{R}\otimes \mathbb{I}_n\right) \\
\tilde{\mathbf{P}}_{\tilde{\mathbf{M}}}&=\tilde{\mathbf{M}}^\top\left(\tilde{\mathbf{M}}\tilde{\mathbf{M}}^\top\right)^{-1}\tilde{\mathbf{M}}, \; \tilde{\mathbf{P}}_{\phi}=\tilde{\mathbf{M}}^\top\mathbf{G}_2^{-1}\frac{\partial \mathbf{G}_2}{\partial\phi}\mathbf{G}_2^{-1}\tilde{\mathbf{M}},\\
\tilde{\mathbf{P}}_{\rho}&=\tilde{\mathbf{M}}^\top\mathbf{G}_2^{-1}\frac{\partial \mathbf{G}_2}{\partial\rho}\mathbf{G}_2^{-1}\tilde{\mathbf{M}},
\end{align*}

\begin{align*}
        \tilde{\mathcal{K}}_2&=\frac{1}{2}\gamma_1\sigma\left(\mathbf{X}^\top\left(\mathbb{I}_T \otimes \mathbf{A}^{-1}\right)^\top\mathbf{C}^\top\mathbf{G}_2^{-1}\tilde{\mathbf{M}}\right)\mbox{diag}\left(\tilde{\mathbf{P}}_{\tilde{\mathbf{M}}}\right),\\
   \tilde{\mathcal{K}}_3 &= \frac{1}{2}\gamma_1\sigma^3\left(\mathbf{X}^\top\left(\mathbb{I}_T \otimes \mathbf{A}^{-1}\right)^\top\mathbf{C}^\top\mathbf{G}_2^{-1}\tilde{\mathbf{M}}\right)\mbox{diag}\left(\tilde{\mathbf{P}}_{\phi}\right),\\
    \tilde{\mathcal{K}}_4 & = \frac{1}{2}\gamma_1\sigma^3\left(\mathbf{X}^\top\left(\mathbb{I}_T \otimes \mathbf{A}^{-1}\right)^\top\mathbf{C}^\top\mathbf{G}_2^{-1}\tilde{\mathbf{M}}\right)\mbox{diag}\left(\tilde{\mathbf{P}}_{\rho}\right),\\
    \tilde{\mathcal{K}}_5 & = \frac{\gamma_2}{4\sigma^4}\sum_{i=1}^{nT}\left(\tilde{\mathbf{P}}_{\tilde{\mathbf{M}}}\right)^2_{i,i},\;
          \tilde{\mathcal{K}}_6 = \frac{\gamma_2}{4}\sum_{i=1}^{nT} \left(\tilde{\mathbf{P}}_{\tilde{\mathbf{M}}}\right)_{i, i}\left(\tilde{\mathbf{P}}_{\phi}\right)_{i, i},\\
           \tilde{\mathcal{K}}_7 & = \frac{\gamma_1 }{\sigma}\left(\left(\frac{\partial \pmb{\mu}_{\mathbf{y}}  }{\partial\rho}\right)^\top \mathbf{G}_2^{-1}\tilde{\mathbf{M}}\right) \mbox{diag}(\tilde{\mathbf{P}}_{\tilde{\mathbf{M}}})+\frac{\gamma_2}{4}\sum_{i=1}^{nT} (\tilde{\mathbf{P}}_{\tilde{\mathbf{M}}})_{i, i}\left(\tilde{\mathbf{P}}_{\rho}\right)_{i, i},\\
    \tilde{\mathcal{K}}_8 & = \frac{1}{4}\gamma_2\sigma^4\sum_{i=1}^{nT} \left(\tilde{\mathbf{P}}_{\phi}\right)^2_{i, i},\\
             \tilde{\mathcal{K}}_9 & =\frac{\gamma_1}{\sigma}\left(\left(\frac{\partial \pmb{\mu}_{\mathbf{y}}  }{\partial\rho}\right)^\top \mathbf{G}_2^{-1}\tilde{\mathbf{M}}\right) \mbox{diag}(\tilde{\mathbf{P}}_{\tilde{\mathbf{M}}})+\frac{1}{4}\gamma_2\sigma^4\sum_{i=1}^{nT} \left(\tilde{\mathbf{P}}_{\phi}\right)_{i, i}\left(\tilde{\mathbf{P}}_{\rho}\right)_{i, i},\\
              \tilde{\mathcal{K}}_{10} & = \gamma_1\sigma\left(\left(\frac{\partial \pmb{\mu}_{\mathbf{y}}  }{\partial\rho}\right)^\top \mathbf{G}_2^{-1}\tilde{\mathbf{M}}\right) \mbox{diag}\left(\tilde{\mathbf{P}}_\rho\right)+\frac{1}{4}\gamma_2\sigma^4\sum_{i=1}^{nT} \left(\tilde{\mathbf{P}}_{\rho}\right)^2_{i, i}
\end{align*}
Additionally, if Assumption~\ref{asum:5} is true, then, $\mathbf{\Delta}=\mathbf{\Delta}_b=\mathbf{0}$
\end{theorem}
\begin{proof}
   See Supplementary File 1
\end{proof}

When the first $b$ temporal components are anchored, the Fisher information for the variance parameter $\sigma^2$ increases from $\tfrac{T}{2\sigma^4}$ to $\tfrac{T+(n-1)b}{2\sigma^4}$, which is considerably larger than in the unconditional case. Moreover, the information associated with the temporal dependence parameter $\phi$ is multiplied by $n$, and an additional term emerges from the conditional mean structure. Similarly, the information for the spatial parameter $\rho$ is amplified by a factor of $b$ and complemented by the contribution of the conditional mean. Altogether, this anchoring strategy substantially enhances the overall efficiency of the model, stabilizes the estimation of the spatial variability, and provides the conditions required to establish the corollary.

This decomposition simplifies both the computation and the interpretation of the contributions of early and later observations in the estimation process, ensuring that the influence of the observed initial periods and the later aggregated data are properly accounted for in the maximum likelihood or quasi-maximum likelihood estimation of the model. 

\section{Numerical Illustrations}

To assess the finite-sample performance of the proposed method, we conduct a Monte Carlo simulation study under a spatial autoregressive (SAR) and temporal AR(1) data-generating process. The data are generated according to the following model:
\begin{equation}
    \mathbf{Y}_t =  \rho \mathbf{W} \mathbf{Y}_t + \mathbf{X}_t \pmb{\beta} +\mathbf{u}_t, \quad
    \mathbf{u}_t = \phi \mathbf{u}_{t-1} + \pmb{\epsilon}_t, \quad t = 1, \dots, T,
\end{equation}
where $\mathbf{X}_t \in \mathbb{R}^{n \times k}$ is the matrix of covariates, $\pmb{\beta} \in \mathbb{R}^k$ is the vector of regression coefficients, $\mathbf{W}$ is a spatial weights matrix, $\rho$ and $\phi$ are the spatial and temporal autoregressive parameters, respectively, and $\pmb{\epsilon}_t$ are independently. To explore the robustness of the estimation procedure under non-normality, we generate errors from a centered Gamma distribution. Specifically, let $\nu_{it} \sim \text{Gamma}(\alpha, \frac{\sigma}{\alpha})$ denote a Gamma random variable with shape $\alpha$ and scale $\frac{\sigma^2}{\alpha}$, then we define
\begin{equation}
    \epsilon_{it} = \nu_{it} - \mathbb{E}[\nu_{it}],
\end{equation}
so that the resulting errors have zero mean and
\begin{align*}
  \mathbb{E}(\epsilon_{it})= 0, \;\mathbb{E}(\epsilon_{it}^2)= \sigma^2, \; \mathbb{E}(\epsilon_{it}^3)=2\alpha\sigma^{3}, \; \mathbb{E}(\epsilon_{it}^4)=3\alpha(\alpha+2)\sigma^4
\end{align*}
and let $\alpha=1$ we obtain that
\begin{align*}
 \mbox{Var}(\epsilon_{it})=\sigma^2, \; \gamma_1=\frac{2\sigma^{3}}{\left(\sigma^2\right)^{\frac{3}{2}}}=2, \;\gamma_2 = \frac{6\sigma^4}{\left(\sigma^2\right)^{\frac{4}{2}}}-3=3
\end{align*}
This setup allows us to investigate the performance of the disaggregation methods under skewed and heavy-tailed error distributions.

In the simulation study, the key parameters are varied over predefined grids. The number of spatial units is set to $n \in \{25, 50\}$, and the number of time periods is $T \in \{10,20, 50, 75, 100, 200\}$. The disaggregation factor takes values $d \in \{0, 1, 5\}$, while the regression coefficients are fixed at $\beta_j = 1$ for all $j = 1, \dots, 3$. The error variance is varied over $\sigma^2 \in \{0.001, 0.01, 0.1, 1, 10\}$, the AR(1) parameter over $\phi \in \{-0.9, -0.6, -0.3, 0, 0.3, 0.6, 0.9\}$, and the spatial autoregressive parameter over $\rho \in \{-0.9, -0.6, -0.3, 0, 0.3, 0.6, 0.9\}$. For each combination of parameters, $R = 500$ Monte Carlo replications are performed. Each element $w_{ij}$ is drawn from a uniform distribution on $[0,1]$, the diagonal is set to zero to prevent self-influence, and each row is normalized so that the weights sum to one. This procedure ensures that $\mathbf{W}$ satisifies Assumption~\ref{asum:2}.

For comparison, we consider three additionally disaggregation strategies:
\begin{enumerate}
    \item \textbf{Proposed:} The estimation procedure proposes in this work.

    \item \textbf{ChowLinE:} To benchmark the proposed method, we implement a version of the classical Chow-Lin disaggregation procedure \cite{chow1971best}. Let $\mathbf{Y}_\text{agg}$ be the aggregated series and $\mathbf{X}_t$ the high-frequency covariates. The Chow-Lin procedure estimates the disaggregated series by combining low-frequency data with high-frequency covariates and imposing an AR(1) structure on the residuals. In the first scenario, the autoregressive parameter $\phi$ is estimated from the aggregated series:
\begin{equation}
    \hat{\mathbf{Y}}^\text{CL}_\text{est-phi} = \mathbf{X} \hat{\boldsymbol{\beta}} + (\mathbf{I} - \hat{\phi} \mathbf{L})^{-1} \hat{\boldsymbol{\epsilon}},
\end{equation}
where $\mathbf{L}$ is the temporal lag operator and residuals $\hat{\boldsymbol{\epsilon}}$ are projected to satisfy the aggregation constraint. This represents an approximation, as the high-frequency temporal dynamics are unknown.
 \item \textbf{ChowLinF:} For fairness, we also consider the hypothetical scenario where the true $\phi$ is known:
\begin{equation}
    \hat{\mathbf{Y}}^\text{CL}_\text{true-phi} = \mathbf{X} \hat{\boldsymbol{\beta}} + (\mathbf{I} - \phi_\text{true} \mathbf{L})^{-1} \hat{\boldsymbol{\epsilon}}.
\end{equation}
This gives the Chow-Lin method an artificial advantage but allows us to evaluate its maximal potential accuracy. Both versions ensure that the high-frequency series exactly aggregate to the observed low-frequency data.
    \item \textbf{Naive:} As a baseline, a naive disaggregation is implemented by equally allocating the aggregate total to each unit:
    \begin{equation}
        \widehat{y}_{i,t}^{\mathrm{naive}} = \frac{y_t}{n}, \quad i=1,\dots,n, \quad t=b+1,\dots,T.
    \end{equation}
\end{enumerate}
The first $d$ periods are assumed to be observed and are kept unchanged for all methods. 
We assess the performance of each disaggregation method using multiple metrics. 
\begin{align}
    \text{RMSE}& = \frac{1}{500}\sum_{r=1}^{500}\sqrt{\frac{1}{nT}\sum_{i=1}^{n}\sum_{t=1}^{T} \left(\hat{y}^{(r)}_{it} - y_{it}^{(r)} \right)^2},\label{eq:RMSE}\\
   \mathrm{EE}_{\theta_i} & = \left| \frac{\frac{1}{500}\sum_{r=1}^{500} \widehat{\mathrm{SE}}^{(r)}_{\mathrm{EE}}(\theta_i) - \sqrt{ \frac{1}{499}\sum_{r=1}^{500} \left(\widehat{\theta}_i^{(r)}-\bar{\theta}_i\right)^2 } }{ \sqrt{ \frac{1}{499}\sum_{r=1}^{500} \left(\widehat{\theta}_i^{(r)}-\bar{\theta}_i\right)^2 } } \right|, \bar{\theta}_i = \frac{1} {500}\sum_{r=1}^{500}\widehat{\theta}_i^{(r)},\label{eq:MAPE}\\
     \text{Spatial } R^2  &=\frac{1}{500 n}\sum_{r=1}^{500} \sum_{i=1}^n R^2\left(\hat{\mathbf{y}}_{i\bullet}^{(r)}, \mathbf{y}_{i\bullet}^{(r)}\right),\label{eq:SpatialR2}\\
     \widehat{\mathrm{Cov}}_{\theta_i} & =\frac{1}{500}\sum_{r=1}^{500}\mathbb{I}\left(\theta_i^{\text{true}}\in \left[ \widehat{\theta}_i^{(r)} - z_{0.975}\,\widehat{\mathrm{SE}}^{(r)}(\theta_i), \; \widehat{\theta}_i^{(r)} +  z_{0.975}\,\widehat{\mathrm{SE}}^{(r)}(\theta_i) \right] \right).\label{eq:Cover}
\end{align}
\begin{figure}[!ht]
    \centering
    \includegraphics[width=15cm]{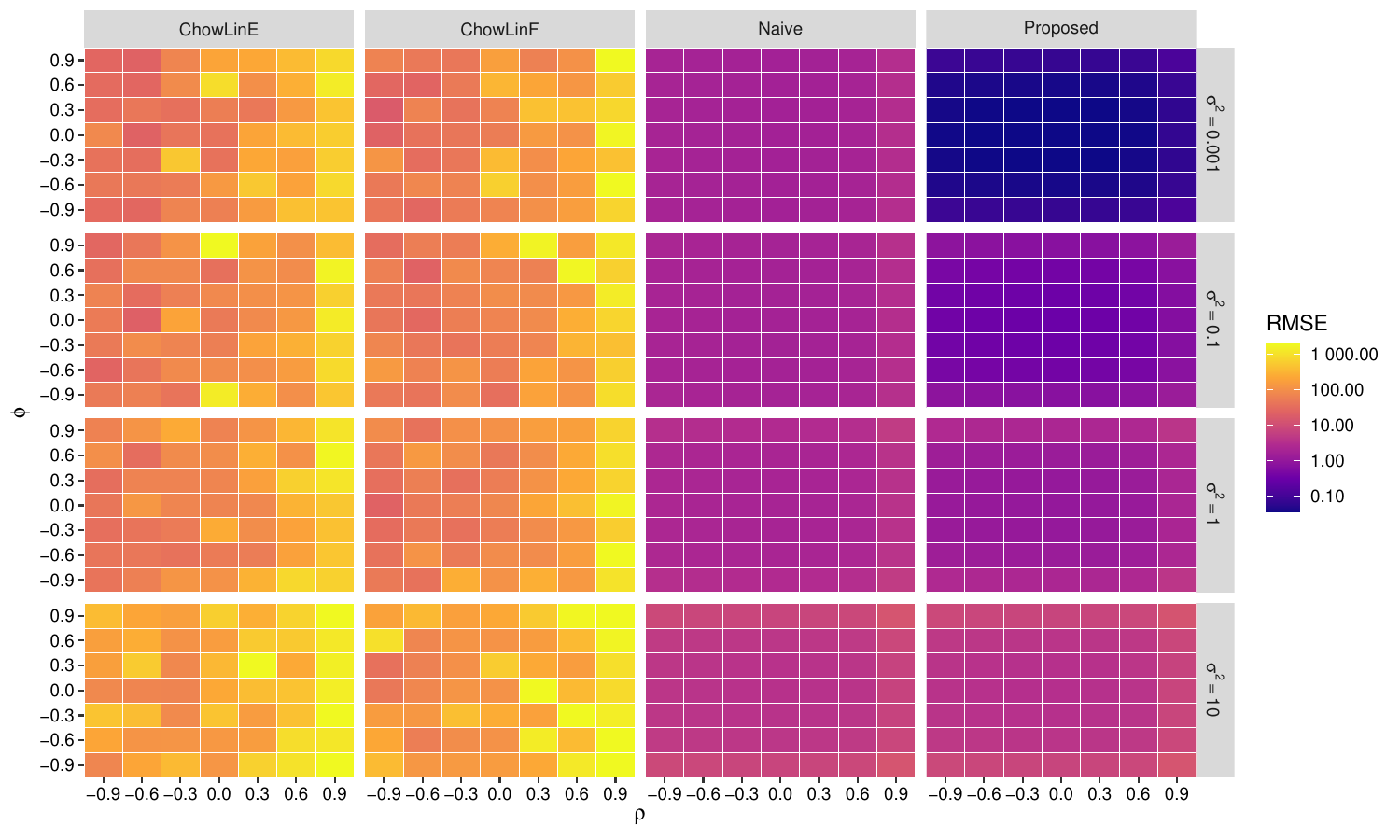}
    \caption{Heatmap of RMSE values for each method across different combinations of $\rho$, $\phi$, and $\sigma^2$ without anchoring ($b=0$). Columns correspond to $\sigma^2$ levels, rows correspond to $\rho$ values, and panels correspond to $\phi$ values.}
    \label{fig:rmse_gridb0}
\end{figure}

\begin{figure}[!ht]
    \centering
    \includegraphics[width=15cm]{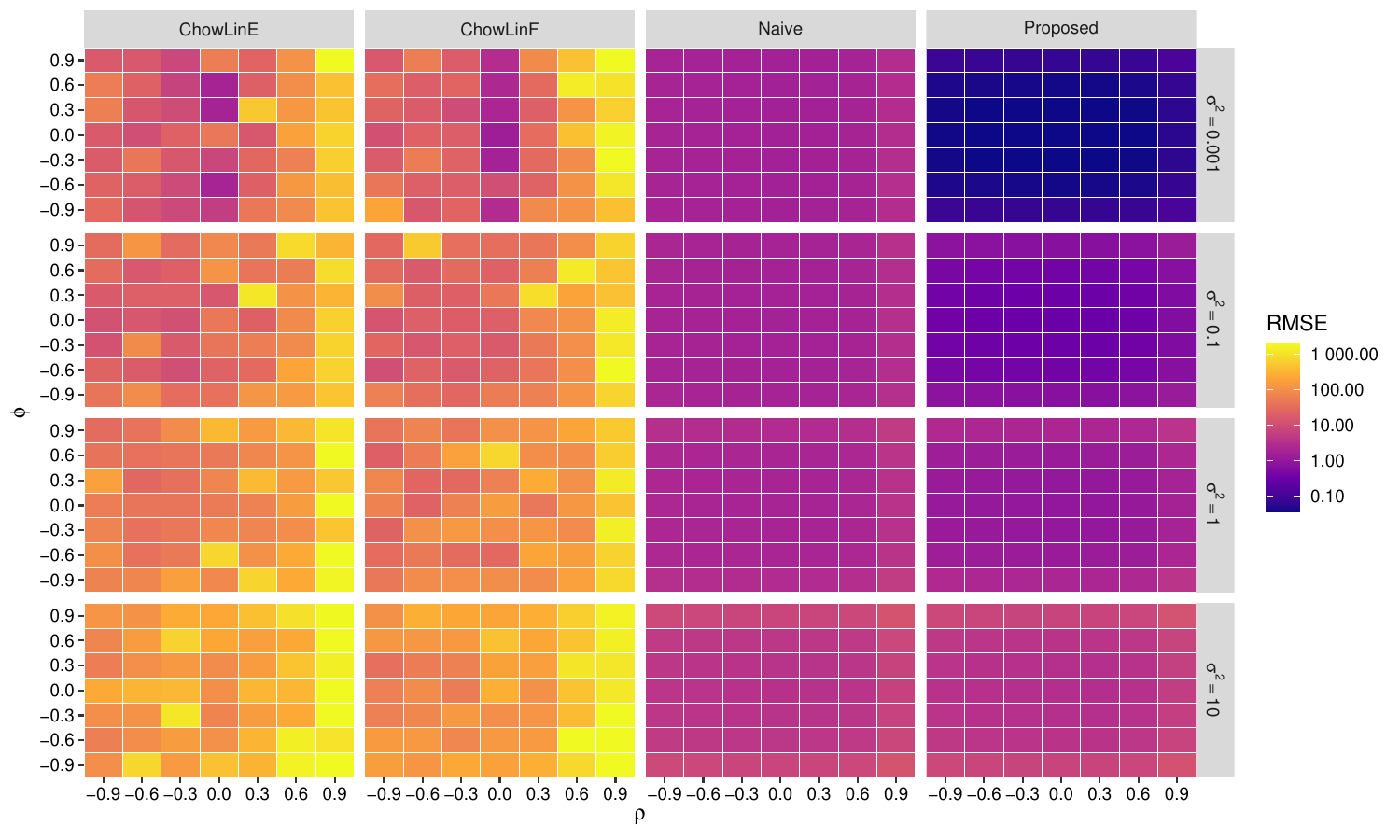}
    \caption{Heatmap of MAPE values for each method across different combinations of $\rho$, $\phi$, and $\sigma^2$ with firsts periods as anchoring ($b\in\{1,5\}$). Columns correspond to $\sigma^2$ levels, rows correspond to $\rho$ values, and panels correspond to $\phi$ values.}
    \label{fig:rmse_gridb1}
\end{figure}

The RMSE results shown in Figure~\ref{fig:rmse_gridb0} indicate that, in the absence of anchoring, both Chow--Lin estimators and the naive approach perform poorly. Chow--Lin E and Chow--Lin F suffer from a pronounced loss of efficiency when anchoring information is unavailable, reflecting once again the inadequacy of temporal disaggregation methods when applied to a purely spatial setting. The naive estimator also performs poorly in this case, as it is unable to exploit any structural information beyond the error variance. In contrast, the proposed method displays good performance when the error variance is small, achieving substantially lower RMSE levels than the benchmarks. However, when the error variance becomes large—on the order of ten times the magnitude of the regression coefficients—the proposed method progressively loses its advantage and its RMSE approaches that of the naive estimator. In this regime, the signal-to-noise ratio is extremely low, and the data contain insufficient information to support meaningful reconstruction.

When anchoring is introduced in Figure~\ref{fig:rmse_gridb1}, the overall picture remains largely unchanged for the competing benchmarks. The Chow--Lin estimators improve slightly relative to the no-anchoring case, but they continue to exhibit poor performance and remain clearly dominated by the proposed approach. The naive estimator is essentially unaffected by anchoring, as expected, since it does not incorporate this source of information. By contrast, the proposed method retains its favorable properties under anchoring, behaving consistently across scenarios and maintaining lower RMSE levels whenever the error variance is not excessively large. This confirms that anchoring strengthens reconstruction only when the estimation framework is properly aligned with the data-generating process.

Importantly, these conclusions are drawn from simulations covering a wide range of temporal dimensions, including series with very small sample sizes ($T = 10$) as well as much longer series ($T = 100$). The results therefore provide strong evidence that the proposed method is robust to both small and large values of $T$. Nonetheless, certain extreme dependence regimes remain challenging for all estimators. When $\rho$ is close to one, all methods exhibit their worst performance, reflecting the effective loss of independent information. Similarly, when $|\phi|$ approaches one, the autoregressive component becomes nearly nonstationary, and both the naive and the proposed estimators experience a deterioration in performance. Even in these adverse settings, however, the relative behavior of the methods remains consistent with the broader findings of the study.

\begin{figure}[!ht]
    \centering
    \includegraphics[width=15cm]{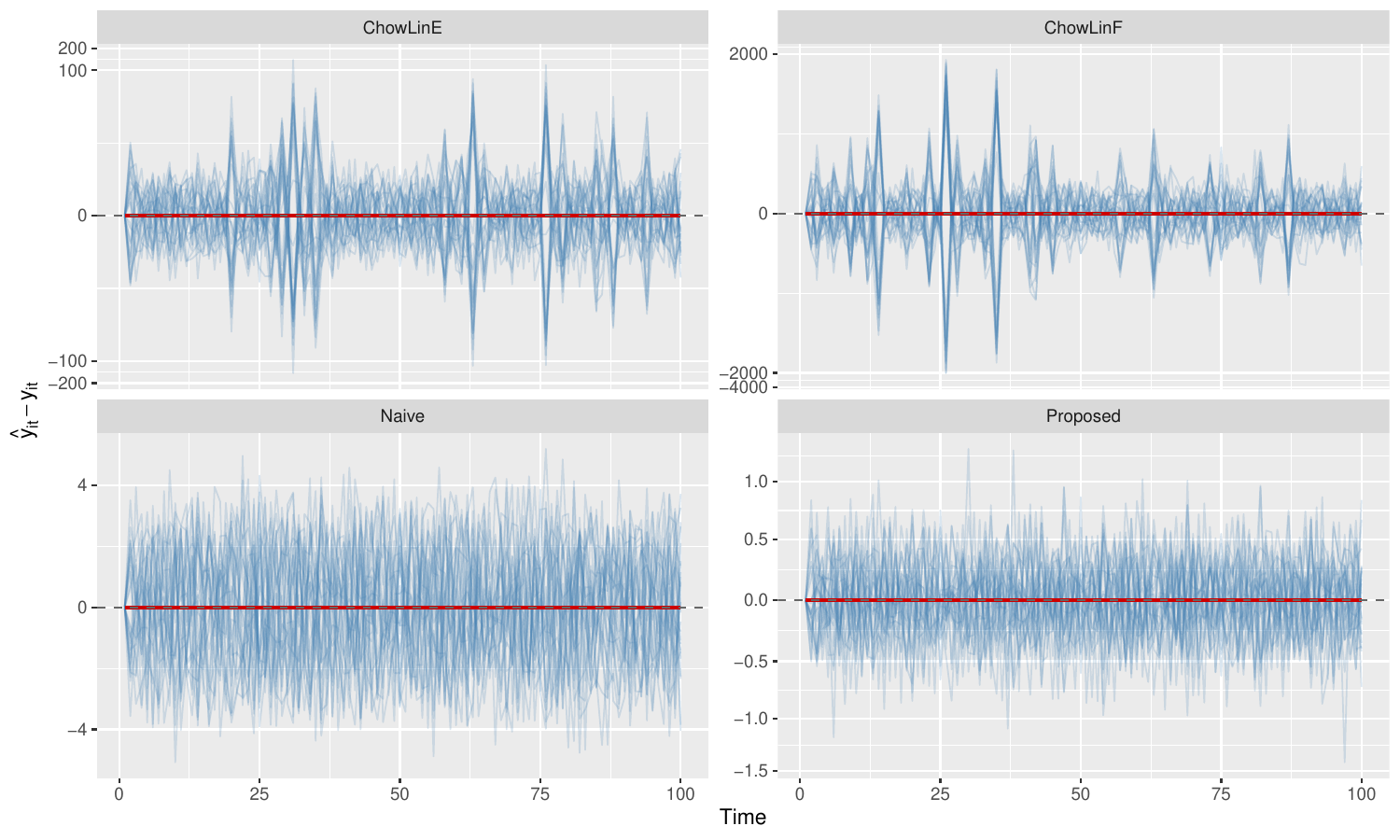}
    \caption{Disaggregation errors  $\hat y_{it}-y_{it}$ for a representative Monte Carlo replication with $t=1,\ldots,100$ and $i=1,\ldots,25$, under $(\rho,\phi,\sigma) = (-0.3,-0.3,0.1)$. Thin lines correspond to spatial unit--specific errors, while the thick red line denotes the cross--sectional average error at each time period.}
    \label{fig:sample}
\end{figure}
Figure~\ref{fig:sample} provides a graphical illustration of the disaggregation performance for a single representative Monte Carlo replication. The purpose of the figure is purely illustrative and complementary to the numerical results reported in the simulation  tables. In particular, it visualizes the time--series behavior and cross--sectional heterogeneity of the disaggregation errors for a fixed parameter configuration, rather than summarizing performance across replications. The figure should therefore not be interpreted as evidence of overall estimator accuracy, which is instead assessed formally through aggregate measures such as  $R^2$ and RMS error across the full set of simulated scenarios Nevertheless, similar qualitative patterns are observed across all parameter configurations characterized by a low innovation variance $\sigma^2$, where disaggregation errors remain tightly concentrated around zero and display limited temporal persistence.

\begin{table}[!h]
\centering
\resizebox{\ifdim\width>\linewidth\linewidth\else\width\fi}{!}{
\fontsize{8}{10}\selectfont
\begin{tabular}[t]{cc|cccc|cccc|cccc|cccccc|cccc|cccc|cccc|cccccc|cccc|cccc|cccc|cccccc|cccc|cccc|cccc|cccccc|cccc|cccc|cccc|cccccc|cccc|cccc|cccc|cccccc|cccc|cccc|cccc|cccccc|cccc|cccc|cccc|cccccc|cccc|cccc|cccc|cccccc|cccc|cccc|cccc|cccccc|cccc|cccc|cccc|cccccc|cccc|cccc|cccc|cccccc|cccc|cccc|cccc|cccccc|cccc|cccc|cccc|cccccc|cccc|cccc|cccc|cccccc|cccc|cccc|cccc|cccccc|cccc|cccc|cccc|cccccc|cccc|cccc|cccc|cccc}
\toprule
\multicolumn{2}{c}{ } & \multicolumn{4}{c}{$(\rho,\phi) = (-0.9,-0.9)$} & \multicolumn{4}{c}{$(\rho,\phi) = (0,0)$} & \multicolumn{4}{c}{$(\rho,\phi) = (0.9,0.9)$} & \multicolumn{4}{c}{$(\rho,\phi) = (0.9,-0.9)$} \\
\cmidrule(l{3pt}r{3pt}){3-6} \cmidrule(l{3pt}r{3pt}){7-10} \cmidrule(l{3pt}r{3pt}){11-14} \cmidrule(l{3pt}r{3pt}){15-18}
$\sigma^2$ & $T$ & ChowE & ChowF & Naive & Prop & ChowE & ChowF & Naive & Prop & ChowE & ChowF & Naive & Prop & ChowE & ChowF & Naive & Prop\\
0.001 & 10 & 0.093 & 0.101 & 0.094 & 0.999 & 0.078 & 0.075 & 0.194 & 1.000 & 0.075 & 0.072 & 0.771 & 0.988 & 0.071 & 0.077 & 0.774 & 0.999\\
0.001 & 20 & 0.045 & 0.043 & 0.098 & 0.999 & 0.034 & 0.046 & 0.197 & 1.000 & 0.048 & 0.041 & 0.776 & 1.000 & 0.054 & 0.046 & 0.791 & 1.000\\
0.001 & 50 & 0.015 & 0.017 & 0.098 & 0.999 & 0.018 & 0.014 & 0.197 & 1.000 & 0.033 & 0.023 & 0.791 & 1.000 & 0.028 & 0.030 & 0.793 & 1.000\\
0.001 & 100 & 0.007 & 0.008 & 0.100 & 0.999 & 0.014 & 0.007 & 0.200 & 1.000 & 0.017 & 0.017 & 0.792 & 1.000 & 0.020 & 0.023 & 0.793 & 1.000\\
\addlinespace
0.100 & 10 & 0.100 & 0.100 & 0.094 & 0.905 & 0.070 & 0.089 & 0.185 & 0.964 & 0.074 & 0.075 & 0.752 & 0.905 & 0.069 & 0.062 & 0.778 & 0.917\\
0.100 & 20 & 0.037 & 0.050 & 0.097 & 0.917 & 0.036 & 0.030 & 0.197 & 0.980 & 0.049 & 0.042 & 0.785 & 0.963 & 0.044 & 0.061 & 0.780 & 0.979\\
0.100 & 50 & 0.013 & 0.014 & 0.099 & 0.924 & 0.012 & 0.017 & 0.199 & 0.983 & 0.031 & 0.026 & 0.801 & 0.972 & 0.031 & 0.028 & 0.789 & 0.977\\
0.100 & 100 & 0.010 & 0.004 & 0.098 & 0.923 & 0.014 & 0.007 & 0.198 & 0.984 & 0.018 & 0.018 & 0.797 & 0.972 & 0.021 & 0.014 & 0.792 & 0.976\\
\addlinespace
1.000 & 10 & 0.103 & 0.095 & 0.095 & 0.558 & 0.084 & 0.069 & 0.195 & 0.743 & 0.060 & 0.070 & 0.739 & 0.659 & 0.054 & 0.060 & 0.777 & 0.717\\
1.000 & 20 & 0.039 & 0.053 & 0.088 & 0.619 & 0.036 & 0.035 & 0.193 & 0.820 & 0.053 & 0.045 & 0.782 & 0.829 & 0.044 & 0.048 & 0.774 & 0.847\\
1.000 & 50 & 0.012 & 0.019 & 0.098 & 0.621 & 0.007 & 0.018 & 0.197 & 0.858 & 0.023 & 0.027 & 0.786 & 0.867 & 0.026 & 0.024 & 0.790 & 0.875\\
1.000 & 100 & 0.006 & 0.008 & 0.097 & 0.619 & 0.008 & 0.007 & 0.199 & 0.866 & 0.017 & 0.018 & 0.784 & 0.863 & 0.020 & 0.019 & 0.806 & 0.893\\
\addlinespace
10.000 & 10 & 0.114 & 0.090 & 0.086 & 0.173 & 0.073 & 0.072 & 0.194 & 0.271 & 0.071 & 0.071 & 0.759 & 0.549 & 0.048 & 0.047 & 0.774 & 0.528\\
10.000 & 20 & 0.039 & 0.046 & 0.090 & 0.227 & 0.027 & 0.038 & 0.196 & 0.378 & 0.036 & 0.043 & 0.735 & 0.655 & 0.046 & 0.042 & 0.794 & 0.653\\
10.000 & 50 & 0.015 & 0.013 & 0.094 & 0.247 & 0.011 & 0.011 & 0.197 & 0.449 & 0.021 & 0.025 & 0.777 & 0.754 & 0.021 & 0.020 & 0.765 & 0.748\\
10.000 & 100 & 0.007 & 0.006 & 0.099 & 0.262 & 0.009 & 0.009 & 0.197 & 0.471 & 0.019 & 0.018 & 0.783 & 0.784 & 0.018 & 0.019 & 0.783 & 0.788\\
\bottomrule
\end{tabular}}
\label{tab:r2b0}
\caption{Average spatial predictive $R^2$ across simulation replications for selected combinations of spatial and temporal dependence parameters $(\rho,\phi)$ without anchoring ($b=0$).  The spatial predictive coefficient of determination is computed with Equation \eqref{eq:SpatialR2} and results are averaged over all Monte Carlo replications.}
\end{table}
In Table~\eqref{tab:r2b0} rows correspond to combinations of the error variance $\sigma^2$ and the temporal dimension $T$, while columns report the mean predictive performance for each estimation method under different dependence scenarios.   Higher values indicate better recovery of the spatial trajectories of the latent disaggregated series.

\begin{table}[!h]
\centering
\resizebox{\ifdim\width>\linewidth\linewidth\else\width\fi}{!}{
\fontsize{8}{10}\selectfont
\begin{tabular}[t]{cc|cccc|cccc|cccc|cccccc|cccc|cccc|cccc|cccccc|cccc|cccc|cccc|cccccc|cccc|cccc|cccc|cccccc|cccc|cccc|cccc|cccccc|cccc|cccc|cccc|cccccc|cccc|cccc|cccc|cccccc|cccc|cccc|cccc|cccccc|cccc|cccc|cccc|cccccc|cccc|cccc|cccc|cccccc|cccc|cccc|cccc|cccccc|cccc|cccc|cccc|cccccc|cccc|cccc|cccc|cccccc|cccc|cccc|cccc|cccccc|cccc|cccc|cccc|cccccc|cccc|cccc|cccc|cccccc|cccc|cccc|cccc|cccccc|cccc|cccc|cccc|cccc}
\toprule
\multicolumn{2}{c}{ } & \multicolumn{4}{c}{$(\rho,\phi) = (-0.9,-0.9)$} & \multicolumn{4}{c}{$(\rho,\phi) = (0,0)$} & \multicolumn{4}{c}{$(\rho,\phi) = (0.9,0.9)$} & \multicolumn{4}{c}{$(\rho,\phi) = (0.9,-0.9)$} \\
\cmidrule(l{3pt}r{3pt}){3-6} \cmidrule(l{3pt}r{3pt}){7-10} \cmidrule(l{3pt}r{3pt}){11-14} \cmidrule(l{3pt}r{3pt}){15-18}
$\sigma^2$ & $T$ & ChowE & ChowF & Naive & Prop & ChowE & ChowF & Naive & Prop & ChowE & ChowF & Naive & Prop & ChowE & ChowF & Naive & Prop\\
\midrule
0.001 & 10 & 0.216 & 0.189 & 0.088 & 0.999 & 0.489 & 0.485 & 0.184 & 1.000 & 0.070 & 0.069 & 0.779 & 1.000 & 0.074 & 0.070 & 0.767 & 1.000\\
0.001 & 20 & 0.172 & 0.141 & 0.094 & 0.999 & 0.467 & 0.471 & 0.190 & 1.000 & 0.062 & 0.050 & 0.782 & 1.000 & 0.065 & 0.056 & 0.790 & 1.000\\
0.001 & 50 & 0.129 & 0.095 & 0.097 & 0.999 & 0.427 & 0.424 & 0.199 & 1.000 & 0.041 & 0.032 & 0.793 & 1.000 & 0.031 & 0.037 & 0.795 & 1.000\\
0.001 & 100 & 0.071 & 0.074 & 0.098 & 0.999 & 0.427 & 0.438 & 0.197 & 1.000 & 0.023 & 0.024 & 0.795 & 1.000 & 0.029 & 0.022 & 0.796 & 1.000\\
\addlinespace
0.100 & 10 & 0.110 & 0.128 & 0.092 & 0.942 & 0.318 & 0.329 & 0.189 & 0.978 & 0.054 & 0.064 & 0.744 & 0.975 & 0.061 & 0.062 & 0.766 & 0.989\\
0.100 & 20 & 0.098 & 0.110 & 0.094 & 0.936 & 0.302 & 0.283 & 0.192 & 0.982 & 0.053 & 0.045 & 0.791 & 0.978 & 0.051 & 0.046 & 0.792 & 0.987\\
0.100 & 50 & 0.068 & 0.065 & 0.097 & 0.929 & 0.187 & 0.176 & 0.196 & 0.984 & 0.036 & 0.030 & 0.798 & 0.975 & 0.032 & 0.029 & 0.791 & 0.981\\
0.100 & 100 & 0.048 & 0.050 & 0.099 & 0.926 & 0.161 & 0.163 & 0.201 & 0.984 & 0.022 & 0.023 & 0.795 & 0.974 & 0.029 & 0.020 & 0.788 & 0.977\\
\addlinespace
1.000 & 10 & 0.049 & 0.061 & 0.085 & 0.753 & 0.111 & 0.128 & 0.183 & 0.830 & 0.059 & 0.076 & 0.731 & 0.902 & 0.058 & 0.046 & 0.753 & 0.926\\
1.000 & 20 & 0.030 & 0.031 & 0.091 & 0.710 & 0.105 & 0.105 & 0.197 & 0.859 & 0.046 & 0.036 & 0.778 & 0.897 & 0.039 & 0.040 & 0.797 & 0.929\\
1.000 & 50 & 0.009 & 0.017 & 0.097 & 0.661 & 0.064 & 0.055 & 0.198 & 0.866 & 0.031 & 0.028 & 0.781 & 0.882 & 0.030 & 0.023 & 0.787 & 0.901\\
1.000 & 100 & 0.013 & 0.015 & 0.097 & 0.640 & 0.049 & 0.046 & 0.199 & 0.869 & 0.019 & 0.018 & 0.782 & 0.876 & 0.017 & 0.019 & 0.788 & 0.889\\
\addlinespace
10.000 & 10 & 0.002 & 0.009 & 0.081 & 0.556 & 0.013 & 0.011 & 0.178 & 0.435 & 0.045 & 0.039 & 0.707 & 0.825 & 0.035 & 0.042 & 0.753 & 0.808\\
10.000 & 20 & 0.003 & 0.000 & 0.087 & 0.452 & 0.004 & 0.010 & 0.197 & 0.466 & 0.043 & 0.038 & 0.755 & 0.813 & 0.027 & 0.025 & 0.773 & 0.821\\
10.000 & 50 & 0.004 & 0.005 & 0.091 & 0.366 & 0.011 & 0.013 & 0.202 & 0.490 & 0.024 & 0.022 & 0.769 & 0.801 & 0.023 & 0.019 & 0.774 & 0.806\\
10.000 & 100 & 0.003 & 0.001 & 0.096 & 0.320 & 0.006 & 0.007 & 0.198 & 0.499 & 0.014 & 0.015 & 0.784 & 0.808 & 0.017 & 0.017 & 0.786 & 0.810\\
\bottomrule
\end{tabular}}
\label{tab:r2b1}
\caption{Average spatial predictive $R^2$ across simulation replications for selected combinations of spatial and temporal dependence parameters $(\rho,\phi)$ with the firsts $b$ periods and anchoring ($b\in\{1,2\}$).  The spatial predictive coefficient of determination is computed with Equation \eqref{eq:SpatialR2} and results are averaged over all Monte Carlo replications.}
\end{table}

Tables~\ref{tab:r2b0} and~\ref{tab:r2b1} report the average spatial predictive $R^2$ between the reconstructed and the original latent series, computed as the average coefficient of determination across all $n$ spatial units. This metric provides a complementary perspective to RMSE by directly assessing the ability of each method to recover the spatial trajectories of the disaggregated data. Higher values indicate better reconstruction accuracy and closer alignment with the true underlying series.

In the absence of anchoring (Table~\ref{tab:r2b0}), both Chow--Lin variants and the naive approach exhibit uniformly poor predictive performance. Chow--Lin E and Chow--Lin F yield very low $R^2$ values across all configurations, often close to zero, indicating a near failure to recover the spatial signal. The naive estimator performs slightly better in some dependence regimes, but its $R^2$ remains modest and largely insensitive to changes in $T$, reflecting its reliance solely on the error variance. By contrast, the proposed method achieves extremely high $R^2$ values when the error variance is small, frequently close to one, even for short series with $T=10$. This demonstrates that the proposed estimator can accurately reconstruct spatial trajectories in low-noise environments. However, as the error variance increases substantially—particularly when $\sigma^2 = 10$, which implies a signal-to-noise ratio heavily dominated by noise—the predictive $R^2$ of the proposed method deteriorates and approaches that of the naive benchmark. In this regime, all methods struggle to recover the latent dynamics, as the data carry limited informative content.

When anchoring is introduced (Table~\ref{tab:r2b1}), the overall qualitative patterns remain consistent. The Chow--Lin estimators show some improvement relative to the no-anchoring case, especially for low values of $\sigma^2$, but their predictive $R^2$ remains low and far below that of the proposed method. This confirms that anchoring alone is insufficient to compensate for a misspecified dependence structure. The naive estimator remains largely unaffected by anchoring, as expected. In contrast, the proposed method continues to exhibit strong predictive performance whenever the error variance is moderate or small, with high $R^2$ values across a broad range of dependence parameters. Importantly, these results are obtained using the full range of temporal dimensions considered in the simulations, from very short series ($T=10$) to much longer ones ($T=100$), providing clear evidence that the proposed estimator is robust to both small and large values of $T$. Performance deteriorates for all methods when spatial dependence $\rho$ approaches one or when $|\phi|$ approaches unity, where the autoregressive component becomes nearly nonstationary. In these challenging regimes, even the proposed method experiences a decline in $R^2$, and the naive and proposed approaches tend to converge in performance, reflecting the fundamental difficulty of reconstructing spatial trajectories under near-degenerate dependence structures.

\begin{figure}[!ht]
    \centering
    \includegraphics[width=15cm]{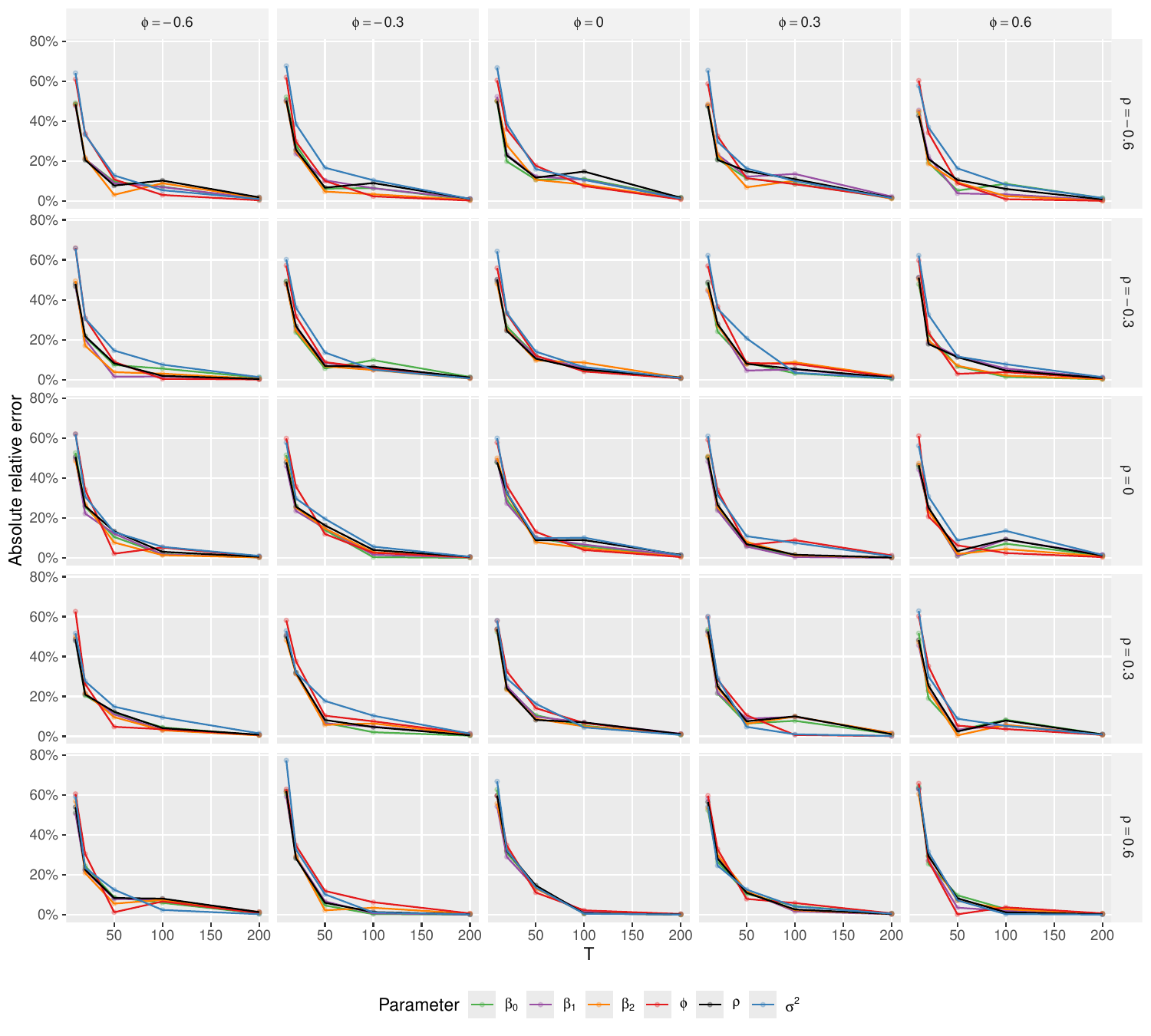}
    \caption{Absolute relative error between the estimated standard errors obtained from the proposed estimating equation approach and the empirical Monte Carlo standard deviations using Equation~\eqref{eq:MAPE} without anchoring $(b=0)$}
    \label{fig:EEMC}
\end{figure}
In Figure~\ref{fig:EEMC} Smaller values indicate closer agreement between the asymptotic variance estimator and the empirical variability observed across simulations.

\begin{figure}[!ht]
    \centering
    \includegraphics[width=15cm]{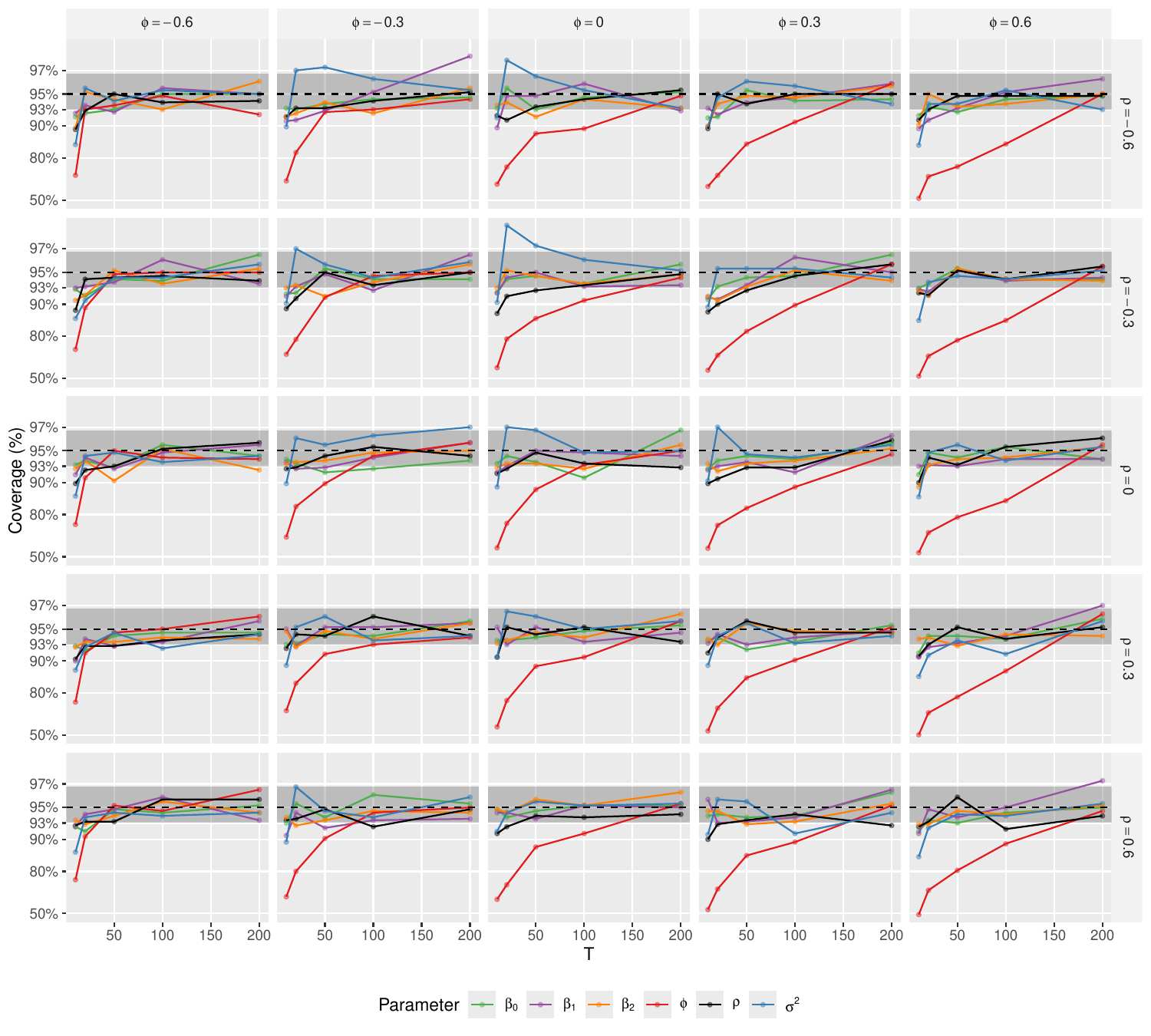}
    \caption{Empirical coverage probabilities of nominal $95\%$ confidence intervals computed over $500$ Monte Carlo simulations usign Equation~\eqref{eq:Cover}. The shaded region represents the exact binomial Monte Carlo uncertainty band under $X \sim \mathrm{Binomial}(500, 0.95)$, given by the interval $\left[q_{0.025}/500,\; q_{0.975}/500\right]$. $T=200$ are included for shown the trend of $\hat{\phi}$ estimator.} 
    \label{fig:Cover}
\end{figure}
Figure~\ref{fig:EEMC} evaluates the accuracy of the asymptotic variance estimator associated with the proposed estimating equation approach by comparing the estimated standard errors with the empirical Monte Carlo standard deviations. The figure reports the absolute relative error, so smaller values indicate closer agreement between theoretical and empirical variability. Overall, the results show a clear improvement as the temporal dimension $T$ increases, with the relative error decreasing markedly across all parameters. This pattern is consistent with asymptotic theory and provides evidence that the variance estimator becomes increasingly reliable as more information is available. For moderate values of $T$, the estimator already achieves reasonable accuracy, particularly for the regression coefficients, while the largest discrepancies are observed for the dependence parameters $\phi$ and $\rho$, which are well known to be more difficult to estimate in finite samples.

The figure also highlights that extreme dependence regimes pose challenges to variance estimation. When $\rho$ is close to one or when $\phi$ approaches $\pm 1$, the absolute relative error increases for all parameters, reflecting the near-degeneracy of the information matrix in these settings. Nevertheless, even in these adverse cases, the proposed variance estimator improves steadily with $T$ and does not exhibit explosive behavior. This robustness is noteworthy given that the results are obtained without anchoring ($b=0$), indicating that the estimating equation framework delivers a stable approximation to the empirical variability even under limited structural information.

Figure~\ref{fig:Cover} complements this analysis by reporting empirical coverage probabilities of nominal $95\%$ confidence intervals under anchoring. The shaded region represents the exact binomial Monte Carlo uncertainty band, providing a principled benchmark for assessing correct coverage. For small values of $T$, we report confidence intervals for $\sigma^2$ based on a chi--square reference distribution. Although such intervals are not theoretically exact under general spatio--temporal dependence, previous work shows that chi--square or Bartlett--type corrections can substantially improve coverage in small samples by compensating for scale distortions and skewness of quadratic forms \cite{CorrectVariance}.

For most parameters and dependence configurations, coverage probabilities approach and eventually fall within the Monte Carlo confidence band as $T$ increases, confirming that the proposed standard error estimator leads to well-calibrated inference in moderate to large samples. As expected, coverage is more distorted for small $T$ and in scenarios with strong spatial dependence ($\rho$ close to one) or near-nonstationary temporal dynamics ($|\phi|$ close to one). In these cases, all parameters tend to exhibit undercoverage, reflecting the intrinsic difficulty of inference when effective sample information is weak.

Taken together, Figures~\ref{fig:EEMC} and~\ref{fig:Cover} provide a coherent picture of the inferential properties of the proposed method. The variance estimator accurately tracks empirical variability as sample size increases, and the resulting confidence intervals achieve close-to-nominal coverage across a wide range of scenarios. Deviations from nominal behavior can be traced directly to extreme dependence regimes rather than to failures of the estimation procedure itself. These results reinforce the conclusion that the proposed approach supports reliable inference for spatial disaggregation problems, even in challenging finite-sample settings, provided that the dependence structure is not near-degenerate.

For the autoregressive parameter $\phi$, alternative finite-sample corrections could in principle be considered. In particular, \cite{sorbye2022finite} established that confidence intervals based on asymptotic normality may suffer from substantial coverage distortions in small samples, and proposes bias-reduced or median-unbiased constructions to improve inference for $\phi$ when $T$ is small. While such approaches are beyond the scope of the present simulation study, they could be incorporated in future work to further refine finite-sample inference for dynamic parameters.

\section{Discussion and Conclusion}

This paper develops a unified theoretical and empirical framework for the spatial disaggregation of time series observed only at an aggregated level. We consider a setting in which the latent disaggregated series exhibit both spatial dependence, modeled through a SAR structure, and temporal dependence, captured by an AR(1) process. Under linear aggregation constraints, this framework allows the recovery of unobserved spatial trajectories while explicitly accounting for the complex spatiotemporal dependence structure that characterizes many applied problems. By integrating these elements, the proposed approach extends classical disaggregation methods beyond purely temporal settings and provides a statistically coherent foundation for spatial disaggregation under uncertainty.

From a theoretical standpoint, we derive the generalized least squares estimator for the disaggregated series and establish its identifiability, consistency, and asymptotic normality. Closed-form expressions for the asymptotic covariance matrix are obtained under Gaussian innovations, and a robust sandwich-type correction is derived to accommodate non-Gaussian errors with finite fourth moments. Special attention is given to the behavior of the estimators as the spatial and temporal dependence parameters approach the boundaries of the stationarity region. These results clarify the sources of instability that arise when dependence becomes strong and provide explicit variance expressions that remain valid across a wide range of admissible data-generating processes.

A central methodological contribution of the paper is the treatment of anchoring, whereby a small number of initial disaggregated periods are observed. We show that anchoring fundamentally alters the information structure of the problem. In particular, it mitigates the confounding between the spatial autoregressive parameter and the error variance, substantially increasing Fisher information and stabilizing estimation. The resulting asymptotic theory demonstrates that even a limited amount of anchoring can lead to large efficiency gains, especially for the spatial dependence parameter and the variance component, while preserving the validity of inference for the remaining periods that are observed only in aggregated form.

The Monte Carlo simulation study provides strong finite-sample support for the theoretical results. Across a wide range of configurations—including small and large temporal dimensions, varying degrees of spatial and temporal dependence, and both Gaussian and non-Gaussian disturbances—the proposed method consistently outperforms classical benchmarks in terms of reconstruction accuracy. In the absence of anchoring, both Chow--Lin variants and the naive benchmark perform poorly in spatial settings, with Chow--Lin suffering from the loss of its temporal anchoring mechanism. The proposed method, by contrast, achieves low RMSE and high spatial predictive $R^2$ when the signal-to-noise ratio is moderate, and degrades gracefully as noise dominates. When anchoring is introduced, Chow--Lin methods improve only marginally and remain clearly dominated, whereas the proposed approach maintains robust performance across all values of $T$, from very short series to longer panels.

The inferential properties of the method are further confirmed by the behavior of the estimated standard errors and the empirical coverage of confidence intervals. The asymptotic variance estimator closely tracks the empirical Monte Carlo variability as $T$ increases, yielding confidence intervals with coverage near the nominal level. Deviations from nominal coverage are confined to extreme dependence regimes—such as $\rho$ near one or $|\phi|$ close to unity—where all methods struggle due to near-nonstationarity and a loss of effective information. These patterns reinforce the conclusion that remaining discrepancies are intrinsic to the difficulty of the problem rather than artifacts of the estimation procedure.

Overall, the results demonstrate that reliable spatial disaggregation requires methods that are explicitly designed for spatiotemporal dependence. Simple or temporally oriented approaches do not automatically transfer to spatial contexts and may lead to misleading reconstructions and inference. By contrast, the framework developed in this paper provides a rigorous and flexible solution that combines sound asymptotic theory with strong finite-sample performance. Future work may extend this approach to higher-order temporal dynamics, alternative spatial operators, or settings with time-varying aggregation schemes, further broadening the applicability of spatial disaggregation methods in empirical research.

\section*{Supplementary Material}
\textbf{Supplementary File 1}: This file contains all mathematical proofs and technical details.\label{sf1}


\begin{thebibliography}{16}

\bibitem{CorrectVariance}
\begin{barticle}[author]
\bauthor{\bsnm{Chan},~\bfnm{Ngai~Hang}\binits{N.~H.}},
  \bauthor{\bsnm{Chen},~\bfnm{Kun}\binits{K.}} \AND
  \bauthor{\bsnm{Yau},~\bfnm{Chun~Yip}\binits{C.~Y.}}
(\byear{2014}).
\btitle{{On the Bartlett correction of empirical likelihood for Gaussian
  long-memory time series}}.
\bjournal{Electronic Journal of Statistics}
\bvolume{8}
\bpages{1460 -- 1490}.
\bdoi{10.1214/14-EJS930A}
\end{barticle}
\endbibitem

\bibitem{chow1971best}
\begin{barticle}[author]
\bauthor{\bsnm{Chow},~\bfnm{Gregory~C}\binits{G.~C.}} \AND
  \bauthor{\bsnm{Lin},~\bfnm{An-loh}\binits{A.-l.}}
(\byear{1971}).
\btitle{Best linear unbiased distribution and extrapolation of economic time
  series by related series}.
\bjournal{Review of Economics and Statistics}
\bpages{372--375}.
\end{barticle}
\endbibitem

\bibitem{cuevas2015}
\begin{barticle}[author]
\bauthor{\bsnm{Cuevas},~\bfnm{Angel}\binits{A.}},
  \bauthor{\bsnm{Quilis},~\bfnm{Enrique~M.}\binits{E.~M.}} \AND
  \bauthor{\bsnm{Espasa},~\bfnm{Antoni}\binits{A.}}
(\byear{2015}).
\btitle{Quarterly Regional GDP Flash Estimates by Means of Benchmarking and
  Chain Linking}.
\bjournal{Journal of Official Statistics}
\bvolume{31}
\bpages{627--647}.
\bdoi{10.1515/JOS-2015-0038}
\end{barticle}
\endbibitem

\bibitem{gelfand2019handbook}
\begin{bincollection}[author]
\bauthor{\bsnm{Gelfand},~\bfnm{Alan~E}\binits{A.~E.}},
  \bauthor{\bsnm{Diggle},~\bfnm{Peter~J}\binits{P.~J.}},
  \bauthor{\bsnm{Fuentes},~\bfnm{Montserrat}\binits{M.}} \AND
  \bauthor{\bsnm{Guttorp},~\bfnm{Peter}\binits{P.}}
(\byear{2019}).
\btitle{Handbook of Environmental and Ecological Statistics}.
\bpublisher{CRC Press}.
\end{bincollection}
\endbibitem

\bibitem{guerrero1999temporal}
\begin{barticle}[author]
\bauthor{\bsnm{Guerrero},~\bfnm{V{\'\i}ctor~M}\binits{V.~M.}} \AND
  \bauthor{\bsnm{Nieto},~\bfnm{Fabio~H}\binits{F.~H.}}
(\byear{1999}).
\btitle{Temporal and contemporaneous disaggregation of multiple economic time
  series}.
\bjournal{Test}
\bvolume{8}
\bpages{459--489}.
\end{barticle}
\endbibitem

\bibitem{han2024sarn}
\begin{binproceedings}[author]
\bauthor{\bsnm{Han},~\bfnm{Bin}\binits{B.}} \AND
  \bauthor{\bsnm{Howe},~\bfnm{Bill}\binits{B.}}
(\byear{2024}).
\btitle{SARN: Structurally-Aware Recurrent Network for Spatio-Temporal
  Disaggregation}.
In \bbooktitle{Proceedings of the 32nd ACM International Conference on Advances
  in Geographic Information Systems}
\bpages{338--349}.
\end{binproceedings}
\endbibitem

\bibitem{jammalamadaka2006higher}
\begin{barticle}[author]
\bauthor{\bsnm{Jammalamadaka},~\bfnm{S~Rao}\binits{S.~R.}},
  \bauthor{\bsnm{Rao},~\bfnm{T~Subba}\binits{T.~S.}} \AND
  \bauthor{\bsnm{Terdik},~\bfnm{Gy{\"o}rgy}\binits{G.}}
(\byear{2006}).
\btitle{Higher order cumulants of random vectors and applications to
  statistical inference and time series}.
\bjournal{Sankhy{\=a}: The Indian Journal of Statistics}
\bpages{326--356}.
\end{barticle}
\endbibitem

\bibitem{lee2004asymptotic}
\begin{barticle}[author]
\bauthor{\bsnm{Lee},~\bfnm{Lung-Fei}\binits{L.-F.}}
(\byear{2004}).
\btitle{Asymptotic distributions of quasi-maximum likelihood estimators for
  spatial autoregressive models}.
\bjournal{Econometrica}
\bvolume{72}
\bpages{1899--1925}.
\end{barticle}
\endbibitem

\bibitem{lesage2015introduction}
\begin{bbook}[author]
\bauthor{\bsnm{LeSage},~\bfnm{James~P}\binits{J.~P.}} \AND
  \bauthor{\bsnm{Pace},~\bfnm{R~Kelley}\binits{R.~K.}}
(\byear{2015}).
\btitle{Introduction to Spatial Econometrics}.
\bpublisher{CRC press}.
\end{bbook}
\endbibitem

\bibitem{marcellino1999some}
\begin{barticle}[author]
\bauthor{\bsnm{Marcellino},~\bfnm{Massimiliano}\binits{M.}}
(\byear{1999}).
\btitle{Some consequences of temporal aggregation in empirical analysis}.
\bjournal{Journal of Business \& Economic Statistics}
\bvolume{17}
\bpages{129--136}.
\end{barticle}
\endbibitem

\bibitem{moauro2005temporal}
\begin{barticle}[author]
\bauthor{\bsnm{Moauro},~\bfnm{Filippo}\binits{F.}} \AND
  \bauthor{\bsnm{Savio},~\bfnm{Giovanni}\binits{G.}}
(\byear{2005}).
\btitle{Temporal disaggregation using multivariate structural time series
  models}.
\bjournal{The Econometrics Journal}
\bvolume{8}
\bpages{214--234}.
\end{barticle}
\endbibitem

\bibitem{otto2025spatial}
\begin{barticle}[author]
\bauthor{\bsnm{Otto},~\bfnm{Philipp}\binits{P.}},
  \bauthor{\bsnm{Do{\u{g}}an},~\bfnm{Osman}\binits{O.}},
  \bauthor{\bsnm{Ta{\c{s}}p{\i}nar},~\bfnm{S{\"u}leyman}\binits{S.}},
  \bauthor{\bsnm{Schmid},~\bfnm{Wolfgang}\binits{W.}} \AND
  \bauthor{\bsnm{Bera},~\bfnm{Anil~K}\binits{A.~K.}}
(\byear{2025}).
\btitle{Spatial and spatiotemporal volatility models: A review}.
\bjournal{Journal of Economic Surveys}
\bvolume{39}
\bpages{1037--1091}.
\end{barticle}
\endbibitem

\bibitem{proietti2011multivariate}
\begin{barticle}[author]
\bauthor{\bsnm{Proietti},~\bfnm{Tommaso}\binits{T.}}
(\byear{2011}).
\btitle{Multivariate temporal disaggregation with cross-sectional constraints}.
\bjournal{Journal of Applied Statistics}
\bvolume{38}
\bpages{1455--1466}.
\end{barticle}
\endbibitem

\bibitem{sorbye2022finite}
\begin{barticle}[author]
\bauthor{\bsnm{S{\o}rbye},~\bfnm{Sigrunn~H}\binits{S.~H.}},
  \bauthor{\bsnm{Nicolau},~\bfnm{Pedro~G}\binits{P.~G.}} \AND
  \bauthor{\bsnm{Rue},~\bfnm{H{\aa}vard}\binits{H.}}
(\byear{2022}).
\btitle{Finite-sample properties of estimators for first and second order
  autoregressive processes}.
\bjournal{Statistical Inference for Stochastic Processes}
\bvolume{25}
\bpages{577--598}.
\end{barticle}
\endbibitem

\bibitem{tobar2025spatial}
\begin{barticle}[author]
\bauthor{\bsnm{Tobar},~\bfnm{A}\binits{A.}},
  \bauthor{\bsnm{Mir},~\bfnm{A}\binits{A.}},
  \bauthor{\bsnm{Alberich},~\bfnm{R}\binits{R.}},
  \bauthor{\bsnm{Garcia},~\bfnm{I}\binits{I.}},
  \bauthor{\bsnm{Mir{\'o}},~\bfnm{M}\binits{M.}} \AND
  \bauthor{\bsnm{Cruz},~\bfnm{NA}\binits{N.}}
(\byear{2025}).
\btitle{Spatial disaggregation of time series}.
\bjournal{arXiv preprint arXiv:2509.04065}.
\end{barticle}
\endbibitem

\bibitem{van1996weak}
\begin{bbook}[author]
\bauthor{\bsnm{Van Der~Vaart},~\bfnm{W}\binits{W.}} \AND
  \bauthor{\bsnm{Wellner},~\bfnm{Jon~A}\binits{J.~A.}}
(\byear{1996}).
\btitle{Weak convergence}.
\bpublisher{Springer}.
\end{bbook}
\endbibitem

\end{thebibliography}
\end{document}